\documentclass[11pt,letterpaper]{article}
\usepackage[margin=1in]{geometry}
\usepackage[T1]{fontenc}
\usepackage{lmodern,microtype,amsmath}
\usepackage{booktabs,tabularx,graphicx}
\usepackage{tikz}
\usetikzlibrary{arrows.meta,calc,positioning}
\usepackage[hidelinks]{hyperref}
\newcommand{\system}{Plait}
\definecolor{paperNavy}{HTML}{25466A}
\definecolor{paperTeal}{HTML}{146E6B}
\definecolor{paperAmber}{HTML}{8F591B}
\definecolor{paperRust}{HTML}{993D36}
\definecolor{paperSlate}{HTML}{54657A}
\definecolor{paperLine}{HTML}{C3CEDA}
\definecolor{paperPale}{HTML}{F3F6FA}
\tikzset{
  pfigure/.style={x=.90cm,y=.54cm,font=\footnotesize,line cap=round,line join=round},
  pbox/.style={draw=paperLine,fill=paperPale,rounded corners=2pt,
    line width=.55pt,align=center,inner sep=4pt},
  pnode/.style={pbox,draw=paperNavy!60,fill=paperNavy!5},
  pactivenode/.style={pbox,draw=paperTeal!70,fill=paperTeal!6},
  ptentative/.style={pbox,draw=paperAmber!70,fill=paperAmber!7,densely dashed},
  pfaultnode/.style={pbox,draw=paperRust!72,fill=paperRust!6},
  ptitle/.style={font=\footnotesize\bfseries,text=paperNavy,align=center},
  prole/.style={pbox,font=\footnotesize\bfseries,minimum width=2.35cm,minimum height=.55cm},
  plife/.style={draw=paperLine,line width=.65pt,densely dashed},
  pmsg/.style={-{Latex[length=1.9mm,width=1.45mm]},line width=.72pt},
  pctl/.style={pmsg,draw=paperNavy},
  pdata/.style={pmsg,draw=paperTeal},
  pfail/.style={pmsg,draw=paperRust,densely dashed},
  pdelay/.style={pmsg,draw=paperAmber,densely dashed},
  pcaption/.style={fill=white,inner xsep=2.5pt,inner ysep=1pt,font=\footnotesize},
  psmall/.style={font=\footnotesize,align=center,inner sep=2pt},
  ptrack/.style={draw=paperLine,line width=.42pt}
}

\newcounter{procedure}
\newcounter{step}[procedure]
\newenvironment{procedure}[2]{%
  \par\medskip\noindent\begin{minipage}{\linewidth}\small
  \refstepcounter{procedure}\label{#1}%
  {\color{paperNavy}\rule{\linewidth}{.75pt}}\par\vspace{2pt}%
  \textbf{Algorithm \theprocedure. #2}\par\vspace{3pt}%
  \begin{tabular}{@{}r@{\hspace{.8em}}p{\dimexpr\linewidth-2.3em\relax}@{}}%
}{%
  \end{tabular}\par\vspace{2pt}%
  {\color{paperLine}\rule{\linewidth}{.45pt}}%
  \end{minipage}\par\medskip
}
\newcommand{\step}[2]{\stepcounter{step}{\color{paperSlate}\scriptsize\arabic{step}} & \hspace*{#1em}#2 \\}
\newcommand{\kw}[1]{\textbf{#1}}
\newcommand{\call}[1]{\textsc{#1}}
\makeatletter
\newenvironment{paperblock}[1]{%
  \par\medskip\noindent\begin{minipage}{\linewidth}\centering\def\@captype{#1}%
}{\end{minipage}\par\medskip}
\makeatother
\title{Plait: Keeping LLM Inference Alive Across Accelerator Vendors and Pipeline Layouts}
\author{Huanbing Lu\\Alibaba Group\\{\small\texttt{luhuanbing.lhb@alibaba-inc.com}}}
\date{}
\begin{document}
\maketitle
\begin{abstract}
Can a language model keep generating for the same request when a
worker fails and the spare accelerator comes from a different vendor?
Plait pairs a remote checkpoint of the input stage with a local
undo image on the sampling stage. Both refer to the last token
published to the scheduler. A replacement can restore attention
and recurrent state by layer, even if the pipeline boundary moves.
We killed the NVIDIA RTX 3090 worker after token 12 in a two-host
BF16 Qwen3.5-35B-A3B pipeline. A T-Head Zhenwu 810E took over its
eight layers. In a separate run it also took four layers from the
surviving accelerator, changing the split from 8/32 to 12/28.
The original request resumed with a single-token step in both
layouts. At the original split, all three protected runs matched
all 28 token IDs from uninterrupted generation. Warm prefix replay
and restart both finished but first differed at token 16 in all
six controls. Median time from the kill signal to the next token
was 4.71\,s with state transfer, 4.74\,s with replay and 33.26\,s
with restart. Before the fault, the median of the per-run mean
token gaps rose from 96\,ms with replay to 396\,ms with synchronous
protection. The result
demonstrates continuity on one greedy workload at a substantial
cost during normal decoding.
\end{abstract}
\section{Introduction}

A request has emitted twelve tokens when its NVIDIA worker dies.
The surviving accelerator holds the last 32 layers of the model.
The spare can run the first eight, but it is a T-Head Zhenwu
810E (PPU). What would it take
for the engine to deliver token thirteen without submitting a second
request? What if the spare should also run four layers that used to
execute on the survivor?

A fresh route can accept new work while the interrupted stream is
lost. Replaying a prefix can regenerate the cache, but it changes
the computation: 43 tokens processed together need not reproduce
the state of a 31-token prefill followed by decoding. We observe a
difference even under greedy sampling. And a process exit alone
does not establish that its device is safe to reuse.

Prior systems recover lost attention caches after worker
failure~\cite{dejavu,raidserve} or move those caches as the
pipeline changes~\cite{remp,pipelive}. Our example combines an
unannounced exit with a change of vendor and layer assignment.
The surviving stage may already have updated its recurrent state
for a token the scheduler has never seen. A replacement must
restore the missing layers and agree with the survivor on which
token to consume next.

\system{} makes the \emph{execution group version} the unit of layout,
device ownership, and communication. Any available voter can propose a
transition. Committed grants authorize workers, and group-local slots
give tensor shards and stages a deterministic order. Workers use direct
peer links. The serving engine owns batching, model state, and KV cache
policy. For protected requests the engine exposes typed views of
live cache blocks. A journal binds them to the request, model, old
epoch and output prefix. Neither a fresh grant without state nor
a valid checkpoint without a fresh grant permits continuation.

We call this separation \emph{rankless}. A collective still has
ordered participants. Their positions expire with the layout;
neither device ownership nor the right to propose the next version
depends on holding a particular position. The data path checks
membership at connection time and carries tensors directly between
the authorized peers. The control plane orders changes to that
membership, not each tensor operation.

We test two properties separately: whether the original request
continues without repeating prefill, and whether its output matches
an uninterrupted run. With the PPU spare, the protected request
satisfied both tests, including when the boundary moved by four
layers. With an NVIDIA A10 spare, even a new request that replayed
the prefix matched the reference. Output equality alone would
therefore have missed the distinction. The price of protecting
each step is visible before the fault: in the matched cross-vendor
experiment, the mean gap between tokens roughly quadrupled.

Sections~\ref{sec:design}--\ref{sec:evaluation} describe the
protocol, its vLLM integration and the experiments. The appendices
separate the underlying runtime and its checks
(Appendices~\ref{app:runtime} and~\ref{app:checks}) from experiments
on service recovery (Appendix~\ref{app:recovery}) and data movement
(Appendix~\ref{app:transport}).

\section{Continuing a request across devices}
\label{sec:design}

After a worker exits, the engine must answer two questions before
launching another forward pass. Which workers may execute the new
layout? Which model state represents the last published token?
The first answer comes from a group version, the second from a
pair of checkpoints.

\subsection{Authority to execute a layer}

Figure~\ref{fig:architecture} shows the boundary between the engine and
the runtime. In a trusted cluster with a live control quorum, any voter
can accept a proposal and a surviving voter can return the receipt for
the same operation ID. Replicas order conflicting grant and version
changes. Workers use committed grants; ingress processes cache the
preferred ready version.
The runtime separates a device, a grant, and a logical position.
A host identity and local ordinal name a device. The deployment
checks that this binding still refers to the expected physical UUID.
A grant ties the device and its incarnation to a group epoch and
monotonic fence. A position is an index into the ordered device list
for a communication scope in that epoch. A failure report and a
release both name the particular grant they affect.

In the two-stage pipeline, the old worker and its replacement both
occupy slot zero, but only the replacement has a grant for the new
epoch. A delayed release for the old epoch cannot free a device in
the new one.

\begin{paperblock}{figure}
  \begin{tikzpicture}[pfigure]
\node[pnode,minimum width=13.85cm,minimum height=.90cm] (engine) at (8.15,0)
  {\textbf{vLLM serving layer}\\Ingress, partition recipes, requests and KV state};
\node[pnode,minimum width=7.65cm,minimum height=.95cm] (control) at (11.1,-2.9)
  {\textbf{Replicated control plane}\\Inventory, grants, manifests and active epoch};
\node[pbox,minimum width=4.15cm,minimum height=.95cm] (planner) at (2.72,-2.9)
  {\textbf{Placement planner}\\Compute, memory, links};
\draw[pctl] (10.9,-.85) -- node[pcaption,right] {Ordered admission} (10.9,-1.99);
\draw[pctl] (planner.east) -- node[pcaption,above=2pt,psmall] {Prepare} (control.west);

\draw[fill=paperTeal!3,draw=paperTeal!48,rounded corners=3pt] (.47,-5.1) rectangle (7.95,-8.3);
\draw[fill=paperAmber!4,draw=paperAmber!68,densely dashed,rounded corners=3pt] (8.35,-5.1) rectangle (15.83,-8.3);
\draw[pctl] (control.south) -- (11.10,-4.43) -| (4.21,-5.08);
\draw[pctl] (11.10,-4.43) -| (12.09,-5.08);
\node[pcaption,psmall] at (7.37,-4.05) {Versioned grants and manifest};
\node[ptitle] at (4.21,-5.66) {Epoch \(e\) \textperiodcentered{} active};
\node[ptitle] at (12.09,-5.66) {Epoch \(e+1\) \textperiodcentered{} preparing};
\foreach \x in {2.01,6.40} {
  \node[pactivenode,minimum width=1.72cm,minimum height=.53cm] at (\x,-6.96) {Worker};
}
\foreach \x in {9.91,14.30} {
  \node[ptentative,minimum width=1.72cm,minimum height=.53cm] at (\x,-6.96) {Worker};
}
\draw[paperTeal,<->,line width=.8pt,>=Latex] (2.98,-6.96) --
  node[pcaption,above,psmall] {Peer tensors} (5.43,-6.96);
\draw[paperAmber,<->,line width=.75pt,densely dashed,>=Latex] (10.88,-6.96) --
  node[pcaption,above,psmall] {Connect peers} (13.33,-6.96);
\node[psmall,text=paperSlate] at (4.21,-7.84) {Group-local TP/PP slots};
\node[psmall,text=paperSlate] at (12.09,-7.84) {Independent links and grants};
\end{tikzpicture}
  \caption{A version binds a layout, its device grants, and its peer
  manifest. The engine manages requests and KV state. Tensor traffic
  travels between workers in the same version.}
  \label{fig:architecture}
\end{paperblock}

Preparing an epoch reserves device and host capacity.
Each worker publishes an endpoint against its grant. When all endpoints
are present, replicas expose a manifest. Workers connect the required
subgroups and acknowledge the same manifest. An engine readiness check
then gates activation. Appendix~\ref{app:runtime} describes how
the same checks apply to planned handoffs and cold rebuilds.

\paragraph{Replacing a stage without reordering the model.}
Listing surviving devices first would put the sampling stage
before the input stage. For a pipeline with one tensor shard per
stage (TP1), the caller instead supplies every prior
grant in pipeline order and the slot to replace. The replicas verify
a bijection with the retired grants, including their fences. The
replacement inherits the slot's device demand. A move between hosts
requires that no other slot remain on the source host; the whole
group reservation there moves to the destination. The replicas
check the sum against both its host and pinned-memory budgets.
On a single host, the reservation stays unchanged. The receipt
preserves all other slots. Reservation does not publish a route.

\subsection{Continuing a protected request}
\label{sec:portable}

Consider two stages, a surviving scheduler and one outstanding
greedy step. Let $k$ count tokens already returned to the scheduler.
The input stage has processed the prefix ending just before token
$k$; the sampling stage has also recorded token $k$. Restoring both
as if they had consumed that token would skip a forward pass.

\paragraph{Publish one cut.}
Before returning the sample, the input worker exports its cursor,
previous outputs, the pending sample, block rows and live layer
state. The standby copies the image to its device and reads it back.
The sample may leave the executor only after the standby commits
the matching receipt and the sampling worker saves its own image
under that receipt. The two images can advance at different times.
The supervisor tracks the last acknowledged pair; a partial upload
cannot displace the committed image. If the installed receipts do
not agree, recovery stops. There is no distributed transaction with
an external client.

\paragraph{Undo one unpublished step.}
The supervisor confirms the failed worker's exit, withdraws its
grant and disconnects the survivor's old communicator. The survivor
may already have sampled token $k+1$. It compares its live pages
to the saved pages, restores changed state, checks the readback and
rewinds the cursor. It rejects a different request or progress beyond
one outstanding step. The replacement reconstructs its input cursor
from the old prefix. The scheduler can then supply token $k$ as the
single input to the next step. If a forward was interrupted, the
executor reruns that same plan without asking for a new one.

\paragraph{Move the boundary.}
Let the old split be $[0,b),[b,L)$ and the new one
$[0,c),[c,L)$ with $b<c<L$. The standby must already hold weights
through layer $c-1$. The survivor exports $[b,c)$ from its saved
image. The export binds the range to the first stage's receipt.
The recipient checks the epoch, model, request, cursor, sample,
block rows and exact coverage of both ranges. It writes the live
views and verifies both images on the device before installing
the request. The survivor starts execution at $c$ but retains its
original allocation. This changes where layers run, not how many
pipeline stages exist.

\begin{paperblock}{figure}
  \begin{tikzpicture}[pfigure]
\node[ptitle,anchor=east] at (3.0,0) {Layer range};
\foreach \x/\range in {5.35/0--7,9.7/8--11,14.05/12--39} {
  \node[ptitle] at (\x,0) {\range};
}
\node[psmall,anchor=east] at (3,-1.25) {Epoch 1\\Token 12};
\node[pnode,minimum width=3.5cm] at (5.35,-1.25) {RTX 3090};
\node[pnode,minimum width=7.42cm] at (11.875,-1.25) {Sampling PPU};
\node[psmall,anchor=east] at (3,-3.65) {State at\\the cut};
\draw[pdata] (5.35,-1.84) -- (5.35,-5.45);
\draw[pdata] (9.7,-1.84) -- (9.7,-5.45);
\draw[pctl] (14.05,-1.84) -- (14.05,-5.45);
\node[psmall,fill=white,text=paperTeal] at (5.35,-3.65) {Copied before\\worker exit};
\node[psmall,fill=white,text=paperTeal] at (9.7,-3.65) {Imported from\\survivor's image};
\node[psmall,fill=white,text=paperNavy] at (14.05,-3.65) {Retained on\\survivor};
\node[psmall,anchor=east] at (3,-6.05) {Epoch 2\\Token 13};
\node[pactivenode,minimum width=7.42cm] at (7.525,-6.05) {Spare PPU};
\node[pnode,minimum width=3.5cm] at (14.05,-6.05) {Sampling PPU};
\end{tikzpicture}
  \caption{State sources for the measured split change. The first
  two ranges arrive at the same device by different paths. Only
  state moves at the cut; the weights are already present.}
  \label{fig:layer-handoff}
\end{paperblock}

The experiments hold exclusive host locks across withdrawal,
release and reacquisition, including the warm spare. A survivor
keeps weights and cache resident behind a closed execution gate.
Returning its old grant ends permission to execute, not physical
occupancy. A shared allocator would need to honor this exclusion
throughout the gap or transfer ownership atomically. Other
deployments in this paper tear down before returning devices.

\section{Implementation}
\label{sec:implementation}

vLLM owns the scheduler request, the model weights and the physical
cache pages. The Rust runtime orders device assignments, checks
grant versions and serializes the state needed to continue a
request. The two hosts exchange pipeline tensors over TCP through
host memory. The control plane does not handle each tensor transfer.

\paragraph{Checking the successor.}
A client can retry the same operation ID at a different voter.
The loader checks the resulting epoch, ordered devices, reservations,
local rank and parallel degree against the launch configuration.
A changed fence invalidates the receipt even if the physical placement
has not changed. A trusted launcher distributes the receipt. The
workers establish fresh peer connections and acknowledge the new
manifest before executing.

\paragraph{Portable state.}
For Section~\ref{sec:portable}, the Rust extension packs each view
by layer, logical page, component, dtype and shape. It copies keys
and values separately and records both the convolution history
and recurrent matrix of a gated delta network (GDN). It excludes
padding and device pointers. A SHA-256 digest covers the typed
header and payload. Two generations isolate an upload from the
last committed image. The survivor keeps its undo data on device.

\paragraph{Which KV positions are live?}
For a prompt of length $p$, the cache contains $p+k-1$ positions
when the engine publishes sample $k$. The scheduler has the new sample
but has not yet fed it through the model. The original format
copied whole attention pages. The compact format copies only the
written rows of the final page for each key and value head. It
retains the physical shape for compatibility checks and copies
both GDN components in full. The same rule applies to the standby,
the survivor's undo image and any layers that change owners.
The decoder rejects a frame from a different format version.

\paragraph{Engine boundary.}
The vLLM adapter maps block rows to tensors and rebinds the request
in its input batch. An experimental executor drives worker RPCs,
fault injection and recovery. It uses synchronous eager execution,
one text request, greedy sampling, TP1 and PP2, with prefix caching
and speculative decoding off. It does not replace the scheduler.

\paragraph{Checking the decision after a failure.}
We replay each of the three voters' write-ahead logs to reconstruct
the old grants, their retirement and the successor's assignment.
This check can detect a premature reservation or a stale release
that changes a successor's rights. It cannot establish that an
accelerator is idle. For that we also require evidence from the
host that ran the failed process. Appendix~\ref{app:checks} gives
the other protocol and device checks.

\section{Evaluation}
\label{sec:evaluation}

We distinguish three outcomes. A service can answer a new request.
An interrupted request can resume on its original scheduler entry
without replaying the prefix. Its output can also match the token
IDs of an uninterrupted run. We check each outcome independently.

\subsection{Can another vendor finish the same request?}
\label{sec:continue}

We ran the original BF16 Qwen3.5-35B-A3B with an RTX 3090 executing
layers 0--7 and a PPU on another host executing layers 8--39.
A second PPU on that host held the first partition. Each independent
start ran an uninterrupted reference before the measured request,
with the same 31 input tokens and 28 greedy outputs. The scheduler
and three Rust voters ran on the NVIDIA host. After token 12 the
controller sent \texttt{SIGKILL} to its own input worker, checked
exit status $-9$ and withdrew the old route. It waited until at
least 3\,s after exit confirmation before checking the device twice
at least 0.5\,s apart. Timings include that wait. We replayed each
voter's log to check grant ownership, retirement, the successor's
fences and rejection of premature replacement. Late reports and
releases for the failed epoch left the active successor unchanged.

\paragraph{Same devices, different recovery policies.}
All three policies paid for the same warm spare. Restart stopped
both remaining model processes, verified both devices idle, reloaded
the two partitions and submitted a new request. Replay used the
resident workers but also submitted a new request. Both fed the
prompt and the 12 published tokens through a 43-token prefill.
State transfer kept the scheduler request and sampling worker and
scheduled one token. We rotated the order of the three policies
across three blocks, using fresh processes for every start.

\begin{paperblock}{table}
\small
\begin{tabular}{@{}lrrrrr@{}}
\toprule
Policy & Exact & Pre-fault gap (ms) & Next token (s) & Range (s) & Final token (s) \\
\midrule
Restart & 0/3 & 93 & 33.258 & 31.558--33.429 & 34.614 \\
Warm replay & 0/3 & 96 & 4.743 & 4.707--4.754 & 6.154 \\
State transfer & 3/3 & 396 & 4.713 & 4.662--4.776 & 6.067 \\
\bottomrule
\end{tabular}
\caption{Three starts per policy. Exact counts complete 28-token
matches. Pre-fault gap is the median of each start's mean interval
over tokens 1--12. Next and final are medians from the kill request
to engine output; range is the observed span for the next token.}
\label{tab:portable}
\end{paperblock}

All nine runs delivered 28 tokens. The six resubmissions preserved
the published prefix and agreed on the next three IDs. At token 16
they produced ID 95845 instead of 95833. The three continuations
matched exactly. The next-token
ranges overlap for state transfer and warm replay
(Table~\ref{tab:portable}). Protection also slowed normal generation.
Across the first 12 steps each protected run sent 211,166,748 bytes
to the spare and copied 844,627,968 bytes locally on the survivor.
The per-run median protection time ranged from 171 to 399\,ms.
From the first output to the last, including the fault, the median
was 10.45\,s with protection versus 7.21\,s with replay.

\paragraph{Failure before publication.}
Separate fault injections interrupted step 13 at three points.
During computation, an event showed that added BF16 matrix work
inside the worker had started but not completed. During transfer,
the receiver verified the first 4,096-byte tensor before the sender
could send the second. During replication, the standby read back
8,798,208 of 17,596,416 payload bytes before cancellation. This
last intervention falls between two copies, not inside one DMA.
The sampling worker had already advanced and changed its live
pages. The executor discarded the upload and restored the survivor
to step 12. Each of the three completed trials matched all 28 IDs.
An earlier compute trial failed clearance: utilization still read
100\% one second after exit. The controller withheld release. We
kept that failure separate and used the longer observation delay
for the completed compute trial and all nine matched starts.

\paragraph{Changing the layer assignment.}
In a separate start we preloaded 12 layers on the spare rather
than eight. At the same cut, the survivor transferred an additional
8,798,819-byte image for layers 8--11
(Figure~\ref{fig:layer-handoff}). Per-layer forward hooks
verified exactly one execution of every layer, with the split
changing from 8/32 to 12/28 at token 13. The scheduler request and
sampling worker survived. The next token took 5.097\,s; all 28 IDs
matched. This run reserves more memory for standby weights and is
not part of Table~\ref{tab:portable}.

\paragraph{How much of a checkpoint is live?}
The attention pages held 1,152 positions, but the first 12
checkpoints used only 31--42. We interleaved four independent
starts per format on the same devices, separate from
Table~\ref{tab:portable}. We excluded and repeated one four-start
block because a voter logged a refused connection.
All eight audited starts preserved the request and matched all
28 IDs. Packing only written KV rows reduced the 12 frames from
211.17 to 156.34\,MB and local undo copies from 844.63 to
625.31\,MB. GDN state accounted for 98.8\% of the remaining
frame bytes. The median pre-fault gap changed little: 276\,ms
for full pages (range 266--301) and 272\,ms for compact pages
(214--425). We observed a 26\% reduction in bytes, but no
consistent reduction in latency. Separate compact-format trials
also matched all 28 IDs after an interrupted upload and after
moving the split to 12/28.

\paragraph{Isolating device changes.}
To change hosts without changing vendors, we moved the first
eight layers from the RTX 3090 to an NVIDIA A10 on a third host.
The PPU still ran the last 32 layers. In one start per policy
with identical code and devices, all three policies matched all
28 IDs. Only state transfer preserved the request and scheduled
one token instead of 43. Restart, state transfer and replay took
77.872, 6.797 and 9.919\,s to the next token, respectively.
Restart includes a three-second wait before checking the stopped
successor workers. Earlier state and replay trials took 9.014
and 74.232\,s. We did not isolate first-use costs and infer no
speedup from these runs.

With three PPUs on one host, replacing the input worker at the
same cut preserved all 28 tokens of that configuration's reference
in one start. The reference itself differed from the mixed-vendor
reference at token 20. We compare a continuation to uninterrupted
execution on its initial layout, not to a universal golden string.

\paragraph{Lost contact without proof of exit.}
In three separate two-host CPU trials, we dropped ingress on the
two established sockets carrying a byte reduction and ownership
receipts. Both flows retransmitted. Each trial rejected four early
rebuilds and four conflicting reservations. A missing receipt
kept the grant held; after healing, a late release could not free
the new grant. In the third case the worker remained drained after
release. These tests isolate partition safety, not accelerated
inference through a network outage.

\subsection{What would a new route recover?}

We also killed the original rank-zero worker of a separate
Blackwell--PPU pipeline. Both a supervised fixed-rank process
group and \system{} reassigned rank zero and served a new request
with matching output. Neither resumed the interrupted stream.
These cold starts test a different property from the single-token
resumption in Table~\ref{tab:portable}. Appendix~\ref{app:recovery}
also separates the time to a new response from the time to reclaim
the old devices.

\subsection{Reproducing the continuation experiment}
\label{sec:reproduction}

Use two hosts. Our input worker ran on an NVIDIA GeForce RTX 3090
(24\,GiB). The other host ran the sampling worker and the spare on
separate \href{https://help.aliyun.com/zh/document_detail/2864586.html}{T-Head
Zhenwu 810E} PPUs (reported as \texttt{PPU-ZW810E}, 97,920\,MiB each).
Environment checks recorded PyTorch 2.13.0 with CUDA 12.9 on NVIDIA
and the vendor build of PyTorch 2.13.0 on the PPUs. The PPU management
tool reported SAIL SDK 2.2.0, HGGC 13.3 and driver 1.3.2.
Plait used one TCP stripe for pipeline transfers with peer RDMA,
local IPC and shared-memory transport disabled. Controller RPCs,
including checkpoint uploads to the spare, traveled over SSH.

The public \href{https://github.com/devillove084/Plait}{Plait runtime}
and \href{https://github.com/devillove084/vllm/tree/plait/v0.31-runtime}{vLLM
fork} are starting points. The experiment used a custom stage executor
on the Plait fork of vLLM 0.31.0. Match the BF16 checkpoint files on
both hosts by SHA-256. Run in text-only eager mode with seed 177,
Triton attention and Triton GDN prefill. Disable prefix caching, set
both the context and batch token limits to 2,048, and reserve 1\,GiB
per worker for the cache. Ignore EOS and submit these IDs directly,
without applying another chat template:
\begin{quote}
\small\ttfamily\raggedright
248045, 846, 198, 139054, 99986, 95880, 139348, 97431, 108922, 3709,
96200, 112418, 95839, 96032, 105434, 3709, 98419, 116503, 96588,
143562, 112770, 1710, 248046, 198, 248045, 74455, 198, 248068, 271,
248069, 271
\end{quote}

All nine uninterrupted references returned the following IDs.
The first 12 end with two consecutive instances of ID 15:
\begin{quote}
\small\ttfamily\raggedright
108922, 123457, 96490, 122333, 3709, 117124, 96581, 220, 21, 18, 15, 15,
220, 98863, 3709, 95833, 104784, 144977, 3709, 126561, 96265, 96114,
109966, 114583, 1710, 97155, 96200, 112418
\end{quote}

Run restart, state transfer and warm replay in that order, then
rotate the order left by one place for each of the next two blocks.
Use the controller's monotonic clock. Record the time immediately
before signaling the worker and on return from each engine step that
produces a token. Subtract the signal time from the timestamps of
outputs 13 and 28. Compare all output IDs with the uninterrupted run
from the same start and record the first mismatch, if any.

Check continuity separately from output equality. Require the original
scheduler request and the survivor's resident request to persist,
both successor workers to acknowledge the checkpoint for token 12,
and the first resumed step to schedule one token. For the changed
split, also match the sender's and receiver's digests for layers
8--11 and check the executed layer ranges at every step.

\section{Related work}
\label{sec:related}

\paragraph{Resuming a pipeline after failure.}
D\'{e}j\`{a}Vu~\cite{dejavu} addresses the same question of where
to resume generation after losing a pipeline worker. Each stage
asynchronously streams its key--value (KV) cache to the next stage
in a ring. The controller tracks replication by worker, microbatch
and generation step. After restoring lost caches, it tells the
pipeline which microbatch and step to reexecute.

In \system{}, the point of recovery is the last token returned to
the scheduler. Before returning that token, the executor pairs a
remote copy of the input stage with a local undo image on the
sampling stage. This matters for a model with recurrent layers:
the survivor may already have overwritten its recurrent state while
computing an unpublished token. Truncating the attention cache would
leave that update in place. We test whether the same greedy request
can continue from the paired images when a PPU replaces the NVIDIA
input worker and the scheduler and sampling worker survive.

\paragraph{Where to restore state.}
RaidServe~\cite{raidserve} reconfigures tensor parallelism (TP)
across surviving GPUs. It reuses resident weights and KV, restores
missing KV from host memory and loads the weight blocks needed
for the new layout. LUMEN~\cite{lumen} chooses checkpoint holders
by load and can redirect interrupted requests away from overloaded
holders. A holder restores the longest contiguous KV prefix and
runs prefill on any missing suffix. SpotServe~\cite{spotserve}
uses the grace period before a spot instance disappears to preserve
progress. Our experiment fixes the destination in advance: a spare
PPU holds the target weights and receives state during normal
decoding. The failed worker gets no opportunity for a final copy.

\paragraph{Moving requests and layers.}
Llumnix~\cite{llumnix} copies a request's completed KV blocks
between instances while the source continues decoding, then pauses
the request to copy the remaining block. ReMP~\cite{remp} maps KV
slices from old ranks to new ones by layer for pipeline parallelism
(PP) and by attention head for TP. PipeLive~\cite{pipelive} overlaps
weight loading and KV migration with inference on the old pipeline.
It patches newly generated KV entries until a final synchronization
allows the pipeline to switch layouts.

Our split change combines recovery with migration. The spare already
has the failed stage's image for layers 0--7. Only the surviving PPU
can supply the state for layers 8--11. It exports those layers from
the image for the same published token, leaving layers 12--39 on the
survivor. Both layouts have two stages. In separate runs that keep
the original split, we compare continuation with warm prefix replay
and restart on the same devices. We measure token agreement with
uninterrupted generation and the cost of protection.

\paragraph{Serving and placement.}
FlexPipe refactors running pipelines to use fragmented
capacity~\cite{flexpipe}. Flying Serving, Shift Parallelism and
OrionInfer switch parallelism at runtime~\cite{flying-serving,shift-parallelism,orioninfer}.
Helix and HexGen-2 plan placement on heterogeneous
devices~\cite{helix,hexgen2}. Orca, vLLM and Sarathi-Serve address
iteration scheduling, paged KV storage and chunked prefill,
respectively~\cite{orca,pagedattention,sarathi-serve}.
DistServe and Mooncake separate prefill from
decoding~\cite{distserve,mooncake}. Our separate prefill/decode
experiment varies the transfer library, holding placement fixed.

\paragraph{Communication and coordination.}
NCCL supports communicator shrink and grow~\cite{nccl};
FlagCX and HetCCL connect accelerators across
vendors~\cite{flagcx,hetccl-mixed-vendor}. Other work addresses
collective scheduling~\cite{taccl,hete-synthesis,preccl} and GPU
communication primitives~\cite{mscclpp}. In \system{}, permission
to use a device is distinct from communicator membership.
The control experiments distinguish ordering updates, as in EPaxos
and Raft~\cite{epaxos,raft}, from rejecting stale authority, as in
Chubby~\cite{chubby}. Routing systems such as Slicer and the
Kubernetes Gateway API Inference Extension select
destinations~\cite{slicer,inference-gateway}. A route change alone
does not establish that the old worker has released its device.

\section{Discussion and limits}
\label{sec:discussion}

\paragraph{What survived.}
The scheduler, sampling worker, supervisor and voter quorum stayed
alive. The standby had compatible weights and logical cache views.
The protocol covers an input-worker exit; losing the sole surviving
undo image or the scheduler would remove state needed to continue.
We did not test arbitrary sampling, concurrent requests, a change of
TP degree, or recovery across incompatible page geometries.
Matching a short greedy stream is a direct observation, not a
guarantee of numerical equivalence across backends. Replay changed
both the prefill shape and the device running the prefix relative
to the reference. The experiment does not isolate their individual
effects.

\paragraph{When is the copy worth paying for?}
Warm replay and state transfer both included the same observation
period after exit. Their time ranges to the next token overlap.
With a 31-token prompt and a 12-token prefix, replay only had to
prefill 43 positions. It delivered the last token sooner when
measured from the first output, even though it repeated that work.
The experiment supplies no break-even context length or failure
rate. On this workload, the reason to pay for protection is to
retain the request and its state, not to reduce elapsed time.

\paragraph{Why the survivor matters.}
A checkpoint of the failed worker alone cannot undo a recurrent
update on a surviving worker. Nor can it supply the four layers
that changed owners. Keeping an image on the survivor solves
both problems for one outstanding step. It also ties the recovery
path to that worker. To survive loss of either stage, another
device would need the sampling stage's state and a way to recover
the scheduler's publication decision.

\paragraph{What still ties a request to hardware?}
A logical layer index tells the recipient where state belongs.
It does not convert an incompatible cache representation or load
missing weights. The changed split required a spare provisioned
for twelve layers, and the survivor retained its old allocation.
Moving execution therefore did not immediately free memory.
Likewise, a new grant cannot stop an old kernel. If the supervisor
cannot confirm exit, the safe outcome is to withhold the device,
even if that delays service indefinitely.

\section{Conclusion}

An ongoing inference request can outlive the process, accelerator
vendor and layer assignment that carried its first steps.
In our 35B pipeline, a PPU continued the NVIDIA worker's request
without repeating prefill, even when four layers moved from the
survivor. The scheduler needed both a valid successor group and
a common committed prefix. With a PPU spare, warm replay returned
the next token in comparable time but diverged at token 16.
With an A10 spare, replay matched the output but still required
a new request. The main performance problem is the cost of copying
state on every step. An optimization must still make each token
recoverable before publishing it.

\paragraph{Use of AI tools.}
Generative AI tools assisted with implementation, regression tests,
analysis of experimental logs, literature review and manuscript preparation.

\bibliographystyle{plain}
\begingroup
\footnotesize
\let\plaitbibliography\thebibliography
\renewcommand{\thebibliography}[1]{\plaitbibliography{#1}\setlength{\itemsep}{1.5pt}\setlength{\parsep}{0pt}}
\bibliography{references}
\endgroup

\clearpage
\appendix
\section{Execution groups, placement and communication}
\label{app:runtime}

A group can change membership without preserving an interrupted
request. This appendix describes that more general operation and
the data paths it configures. Only the continuation protocol in
Section~\ref{sec:portable} restores a protected request.

\subsection{Version changes and cold replacement}

For example, let $x$ be a Blackwell device and $y,z$ two PPUs.
With $x<y<z$ in device order, an epoch can have manifest order
$(x,y)$ and pipeline order $(y,x)$. The worker on $x$ looks up
its grant by identity, then uses position 1 to connect to its
predecessor. After release, a new epoch with order $(x,z)$ assigns
position 0 to $x$ under a higher fence. The same position now names
a different root; the old grant still names only the old assignment.
The canonical manifest digest covers endpoints and grants. For cold
replacement the replicated operation returns the logical order in a
separate receipt. The engine launch must agree with that receipt.

\begin{procedure}{alg:lifecycle}{Install, replace, or revoke a group version}
\step{0}{\kw{Prepare} group \(g\) with \(c\gets\)\call{Reserve}(\(g\), layout, expected state).}
\step{1}{\kw{For each} grant \(p\) in \(c\), publish its endpoint. Expose manifest \(M_c\) once complete.}
\step{1}{Connect each worker to its subgroups. Commit \call{Ready}(\(p,M_c\)) for each matching grant and manifest.}
\step{0}{\kw{On planned switch}, require all ready receipts and a healthy engine \(c\), then commit \((\mathrm{active},\mathrm{draining})\gets(c,e)\) for incumbent \(e\).}
\step{0}{\kw{On fault}, return if its exact grant or host liveness evidence is stale at commit.}
\step{1}{\call{Withdraw} the device or host. \(F\gets\) dependent versions. Revoke \(F\).}
\step{1}{\kw{For each} affected active group, activate its standby in the same commit if it is armed, ready, and outside \(F\).}
\step{0}{\kw{For each} revoked or drained version, fence its execution and verify teardown or exclusive retention of each device before \call{Release}(\(p\)).}
\step{0}{\kw{If} a successor needs retired devices, wait for their grants to return, then run \kw{Prepare} on the feasible layout.}
\end{procedure}

A revoked group can interrupt its in-flight requests. The engine
chooses retry or recovery using its own KV policy. An independent group
keeps its version if none of its resources were withdrawn. A late
release carries the old grant and cannot free a successor's device.
When a planned switch must reuse the same devices, the engine first
closes old admission, drains and tears down the old group, then prepares
the new one. This path has an admission gap.

\paragraph{Cold replacement of one worker.}
The caller supplies the departing grant, the complete set of surviving
device identities, a candidate replacement on the departed worker's
host, and a tensor-parallel degree. The replicas check the grant
against a previously active, now retired epoch. They reject a missing
survivor, a reused member as the spare, an incompatible degree, or a
stale epoch. The operation reuses the old resource budgets. It checks
the candidate incarnation and reserves all devices together. Its
conflict keys cover the group, the requested devices and their host
memory. The result lists survivors in device order, then the spare,
with a fresh grant for each slot. Repeating the operation ID yields
the original result; a different proposal for the same predecessor
cannot create another successor. Activation still requires new
connections and readiness.

\subsection{Changing pipeline depth for new requests}
Consider the no-spare transition in Figure~\ref{fig:layout-change}.
In the original TP2\(\times\)PP2 layout, each pair in a row shares a
stage and performs its TP collectives. The PP subgroups connect
corresponding slots across adjacent rows. With one member withdrawn,
the old manifest cannot describe a complete two-by-two grid.
After the three survivors return their grants, a feasible
TP1\(\times\)PP3 recipe assigns each device an entire stage and
creates new pipeline connections. The engine supplies its stage
partition and starts workers against the new grants. An independent
group on the same host keeps its own grant and peer scope throughout.
The timing to close an affected engine, return a grant, and admit
traffic to the successor is different at each step.

\begin{paperblock}{figure}
  \begin{tikzpicture}[pfigure]
\node[ptitle] at (4.05,0) {Epoch \(e\) \(\cdot\) TP2\(\times\)PP2};
\node[ptitle] at (12.5,0) {Epoch \(e+1\) \(\cdot\) TP1\(\times\)PP3};
\node[anchor=east,text=paperSlate] at (2.95,-1.33) {Stage 0};
\node[anchor=east,text=paperSlate] at (2.95,-3.03) {Stage 1};
\node[pnode,minimum width=.92cm] (a) at (3.75,-1.33) {\(d_1\)};
\node[pfaultnode,minimum width=.92cm] (b) at (5.69,-1.33) {\(d_2\)};
\node[pnode,minimum width=.92cm] (c) at (3.75,-3.03) {\(d_3\)};
\node[pnode,minimum width=.92cm] (d) at (5.69,-3.03) {\(d_4\)};
\draw[paperNavy,<->,>=Latex,line width=.68pt] (a.east) -- (b.west);
\draw[paperNavy,<->,>=Latex,line width=.68pt] (c.east) -- (d.west);
\draw[pdata] (a.south) -- (c.north);
\draw[pdelay] (b.south) -- (d.north);
\node[pcaption,psmall,anchor=west,text=paperRust] at (6.31,-1.33) {Withdrawn};
\draw[pctl] (6.45,-2.25) -- (10.60,-2.25);
\node[psmall] at (8.52,-3.24) {Return old grants\\Reserve survivors};
\node[anchor=west,text=paperSlate] at (13.55,-1.12) {Stage 0};
\node[anchor=west,text=paperSlate] at (13.55,-2.50) {Stage 1};
\node[anchor=west,text=paperSlate] at (13.55,-3.88) {Stage 2};
\node[pactivenode,minimum width=.92cm] (x) at (12.50,-1.12) {\(d_1\)};
\node[pactivenode,minimum width=.92cm] (y) at (12.50,-2.50) {\(d_3\)};
\node[pactivenode,minimum width=.92cm] (z) at (12.50,-3.88) {\(d_4\)};
\draw[pdata] (x.south) -- (y.north);
\draw[pdata] (y.south) -- (z.north);
\node[pactivenode,minimum width=10.6cm,minimum height=.53cm] at (8.15,-5.2)
  {Independent group B \(\cdot\) same version, grant, and stream};
\node[psmall,text=paperSlate] at (8.15,-6.16)
  {Horizontal links are tensor-parallel. Vertical links carry pipeline activations.};
\end{tikzpicture}
  \caption{Logical slot mapping across a no-spare rebuild. The
  numbering identifies devices in this example. The layout binds
  their logical slots anew in each epoch.}
  \label{fig:layout-change}
\end{paperblock}

\paragraph{Composing parallel strategies.}
An execution layout orders workers by data replica (DP), pipeline stage
(PP), prefill context shard (PCP), and tensor shard (TP). These four
dimensions determine the worker count, \(W=d\,p\,c\,t\).
TP varies the tensor slot within a PCP row, PP connects matching slots
in successive stages, and PCP varies the prefill shard at a fixed
tensor slot. Decode context parallelism (DCP) reuses stage workers.
With \(c=1\), its size divides \(t\). With \(c>1\), its size is
\(1\), \(c\), or \(ct\).
An expert-parallel (EP) subgroup spans the \(dct\) workers at one
pipeline stage. Dense DP replicas can have independent versions.
Coupled experts share a version across the replicas they connect.
Each subgroup has its own slot order, connections, and sequence.
Overlapping subgroups share their device grant and staging quota.

An engine can shard tokens across existing workers using sequence
parallelism. In disaggregated serving, prefill and decode can use
different layouts under a compatible KV transfer contract. A route
binds both versions. During a planned drain, an in-flight request
can finish on its bound route.

\paragraph{Three transition paths.}
With spare devices, a ready successor can be activated while the
incumbent drains. When the target needs the same devices, the old engine
must close admission, drain, tear down, and return its grants before the
target can start. If an execution failure revokes the
active epoch, the system can route to a ready armed standby outside
the failure scope. Without one, it rebuilds after capacity becomes
available. A host quarantine can affect several groups. A device
report only revokes groups that hold the affected grant. These paths
share the same activation and release checks. Their availability and
capacity costs differ.

\begin{paperblock}{figure}
  \begin{tikzpicture}[pfigure]
\foreach \x/\name in {1.65/Ingress,5.85/Control voters,10.05/Old engine \(e\),14.25/New engine \(e+1\)} {
  \node[prole] at (\x,0) {\name};
  \draw[plife] (\x,-.56) -- (\x,-10.53);
}
\draw[pdata] (1.65,-1.2) -- node[pcaption,above] {Forward \(r\) on \(e\)} (10.05,-1.2);
\draw[pctl] (5.85,-2.3) -- node[pcaption,above] {Reserve and prepare \(e+1\)} (14.25,-2.3);
\draw[pctl] (14.25,-3.4) -- node[pcaption,above] {Peer and engine readiness} (5.85,-3.4);
\draw[paperNavy!40,line width=.55pt,densely dashed] (.4,-4.58) -- (15.52,-4.58);
\node[pnode,font=\footnotesize\bfseries] at (5.85,-4.58) {Commit \(e+1\) active};
\draw[pctl] (5.85,-5.83) -- node[pcaption,above] {Request old admission close} (10.05,-5.83);
\draw[pctl] (5.85,-6.8) -- node[pcaption,above] {Background route refresh} (1.65,-6.8);
\draw[pdata] (1.65,-7.83) -- node[pcaption,above] {Forward \(r'\) on \(e+1\)} (14.25,-7.83);
\draw[pdata] (10.05,-8.86) -- node[pcaption,above] {Finish \(r\) on \(e\)} (1.65,-8.86);
\draw[pctl] (10.05,-10.0) -- node[pcaption,above] {Stop, then release grants} (5.85,-10.0);
\end{tikzpicture}
  \caption{Planned handoff with spare grants. The directory refresh is
  independent of request arrival. The old stream stays on its original
  engine until completion; grants return after teardown.}
  \label{fig:cutover}
\end{paperblock}

\begin{paperblock}{figure}
  \begin{tikzpicture}[pfigure]
\foreach \x/\name in {1.65/Control voters,5.85/A \(\cdot\) old,10.05/A \(\cdot\) successor,14.25/B \(\cdot\) healthy} {
  \node[prole] at (\x,0) {\name};
  \draw[plife] (\x,-.56) -- (\x,-9.8);
}
\draw[pdata,line width=1pt] (14.25,-.7) -- (14.25,-9.65);
\node[pactivenode,minimum width=2.25cm] at (14.25,-5.2) {Original stream\\continues};
\draw[pfail] (5.85,-1.26) -- node[pcaption,above] {Report A's grant} (1.65,-1.26);
\node[pfaultnode,font=\scriptsize] at (1.65,-2.57) {Withdraw device\\and revoke A};
\draw[pfail] (1.65,-3.91) -- node[pcaption,above] {Cancel old version} (5.85,-3.91);
\draw[pctl] (5.85,-5.05) -- node[pcaption,above] {Stop contexts, return grants} (1.65,-5.05);
\draw[pctl] (1.65,-6.19) -- node[pcaption,above] {Reserve three survivors for TP1\(\times\)PP3} (10.05,-6.19);
\draw[pctl] (10.05,-7.31) -- node[pcaption,above] {Peers connected, engine ready} (1.65,-7.31);
\draw[pctl] (1.65,-8.48) -- node[pcaption,above] {Activate the new version of A} (10.05,-8.48);
\node[psmall,text=paperRust] at (5.85,-9.49) {Reported device stays ineligible};
\end{tikzpicture}
  \caption{Device-scoped recovery with no spare devices. The successor
  can use the three survivors only after their grants return. A
  host-scoped report would also revoke the independent group when
  its device is on the reported host.}
  \label{fig:isolation}
\end{paperblock}

\subsection{Cached routes and local admission}

Native aggregate ingress refreshes its preferred route in the background.
The route binds an endpoint to an execution-group version. Dispatch reads
that cache without contacting a voter. At the engine's HTTP entry point,
the version check, drain gate, and registration of in-flight work precede
dispatch to the scheduler. The gate stops new work without interrupting
requests it has already admitted.

During a compatible layout change on disjoint grants, a cached route may
still reach the old engine after the newer layout becomes preferred. If
the old gate is open, the old engine can serve that request; otherwise it
rejects before dispatch. Losing contact with the directory does not
expire a known native aggregate route. The cache cannot reopen admission,
authorize device reuse, or combine execution state across versions.

\begin{procedure}{alg:admission}{Forward an ordinary request}
\step{0}{Read the cached endpoint and epoch \(e\). Send the attempt with \(e\) and the expected role.}
\step{0}{At the endpoint, register and dispatch the attempt on \(e\) only if the version and role match and the local gate is open.}
\step{0}{On a connection failure before sending or an explicit pre-dispatch rejection, retry from the cache within the deadline. An unknown outcome after sending does not authorize replay.}
\end{procedure}

Temporary overlap requires compatible service semantics and disjoint
devices. A cutover that must exclude all further old-version admissions
would require proof of local gate closure before publishing its successor;
a suspicion of failure does not provide that proof.

\subsection{Online placement}

The engine supplies layout recipes with per-slot work and memory.
Candidates use free, eligible devices. The planner accounts for host
and device capacity. It prices a candidate using profiled compute
rates, the slowest worker in a tensor-parallel stage, and the
collective and pipeline transfers required by the recipe. Directional
bandwidth and latency price cross-host transfers, including shared
ingress and egress. Missing or stale samples defer a comparison that
depends on those links.

A cheap partial layout can lack a usable link to its next host.
For single-group searches with at most 1,024 device subsets up to the
requested width, the planner keeps partial layouts without ranking
them by prefix cost. Larger searches use a bounded beam. Both modes
require a priced, capacity-feasible layout before preparing it.

A TP stage is limited by its slowest shard. A pipeline transfer
consumes both the directed worker path and the hosts' aggregate
ingress and egress. Consequently a local layout can be cheaper than
one using faster devices on separate hosts. On a device withdrawal,
the resource inventory can also eliminate previously feasible
layouts. When a feasible incumbent remains, the planner can keep it
while an alternative is evaluated. If the active layout stops
being feasible, the launch path still requires a valid partition
and newly available grants for every slot.

Let \(C(x)\) be the estimated time for one modeled operation at layout
\(x\), \(H\) the forecast number of operations, \(S\) the estimated
switch cost, and \(\Delta\) the minimum gain. Replacing a feasible
incumbent \(i\) with candidate \(c\) requires
\(H[C(i)-C(c)]>S+\Delta\). This forecast is a ranking heuristic.
The planner also requires fresh observations of the same proposal
before it submits a reservation. Figure~\ref{fig:replan} illustrates
the effect of that gate.

\begin{procedure}{alg:placement}{Confirm a placement before reserving it}
\step{0}{Read inventory and fresh directed samples. \kw{If} a successor is preparing or ready, clear confirmation and return.}
\step{0}{Search feasible layouts for the lowest modeled cost \(C(c)\). Defer if pricing the active layout needs new measurements.}
\step{0}{\kw{If} no \(c\) exists, or \(i\) is feasible and \(H[C(i)-C(c)]\le S+\Delta\), clear confirmation and return.}
\step{0}{\(P\gets\)(recipe, devices, observed versions, probe registrations). \(R\gets\) priced link revisions.}
\step{0}{\kw{If} \(P\ne P_\mathrm{last}\), store \((P_\mathrm{last},R_\mathrm{last},k)\gets(P,R,1)\).}
\step{0}{\kw{Else if} every entry in \(R\) advanced, store \((R_\mathrm{last},k)\gets(R,k+1)\). Otherwise wait.}
\step{0}{\kw{If} \(k\) reaches the threshold, reserve against the observed versions. Retry an ambiguous result with the same operation ID.}
\step{0}{A successful reservation enters Algorithm~\ref{alg:lifecycle}.}
\end{procedure}

\begin{paperblock}{figure}
  \begin{tikzpicture}[pfigure]
\node[ptitle] at (6.2,0) {Transient slowdown};
\node[ptitle] at (12.55,0) {Sustained slowdown};
\draw[ptrack] (8.87,.23) -- (8.87,-4.9);
\node[anchor=east,text=paperSlate] at (2.65,-1.12) {Probe sample};
\node[anchor=east,text=paperSlate] at (2.65,-2.80) {Confirmation};
\node[anchor=east,text=paperSlate] at (2.65,-4.48) {Group};
\foreach \x/\name/\st in {4.0/Healthy/pbox,6.15/Slow \(r_1\)/pfaultnode,8.0/Healthy/pbox,
  10.22/Slow \(r_2\)/pfaultnode,12.25/Slow \(r_3\)/pfaultnode} {
  \node[\st,minimum width=1.43cm] at (\x,-1.12) {\name};
}
\draw[pctl] (6.15,-1.62) -- (6.15,-2.29);
\draw[pctl] (8.0,-1.62) -- (8.0,-2.29);
\draw[pctl] (10.22,-1.62) -- (10.22,-2.29);
\draw[pctl] (12.25,-1.62) -- (12.25,-2.29);
\node[ptentative,minimum width=1.40cm] at (6.15,-2.80) {Count 1};
\node[pbox,minimum width=1.40cm] at (8.0,-2.80) {Clear};
\node[ptentative,minimum width=1.40cm] at (10.22,-2.80) {Count 1};
\node[pnode,minimum width=1.40cm] at (12.25,-2.80) {Count 2};
\draw[pctl] (12.25,-3.33) -- (12.25,-3.70);
\draw[paperTeal,line width=1.15pt] (3.05,-4.48) -- (15.14,-4.48);
\draw[pdata,line width=1.15pt] (15.14,-4.48) -- (16.65,-4.48);
\node[pcaption,psmall] at (6.67,-4.48) {Incumbent \(e\) keeps serving};
\draw[pdelay] (12.25,-3.72) -- (15.14,-3.72) -- (15.14,-4.44);
\node[pcaption,above=2pt,psmall] at (14.78,-3.72) {Reserve and warm};
\node[pcaption,psmall] at (15.55,-4.88) {Activate \(e+1\)};
\draw[pctl] (3.02,-5.5) -- node[below,psmall,text=paperSlate] {Time} (16.15,-5.5);
\end{tikzpicture}
  \caption{Two-window placement confirmation. A single slow sample can
  make a replacement attractive. Only a second distinct observation of
  the same proposal can make it eligible to reserve in this example.}
  \label{fig:replan}
\end{paperblock}

\subsection{Asynchronous peer communication}
\label{sec:async-collectives}

Blocking and request-based calls share each communicator's sequence.
An accepted request owns staging capacity through exchange and
delivery. The caller synchronizes its producer stream and stages the
input before returning from submit. The peer worker then progresses
communication while the caller can run independent device work.
Figure~\ref{fig:async} shows both that overlap and the block pipeline
within an AllReduce.

The native peer request interface accepts AllReduce, AllGather,
ReduceScatter, Broadcast, and Reduce. The operations share submission
and delivery. Each operation selects its own peer exchanges, result
length, and device-copy obligation. The current Python request
wrappers expose AllGather and AllReduce. The vLLM experiments exercise
specific integration paths, so a native request entry point alone
does not imply overlap within an engine workload.

\begin{procedure}{alg:submit}{Submit, deliver, or discard a collective}
\step{0}{\kw{Submit}(\(x\)): require a live communicator and reserve credits for input, result, and a queue slot. Return on capacity failure without advancing the sequence.}
\step{1}{Synchronize the producer stream. Stage \(x\), releasing credits on failure.}
\step{1}{\(h\gets\)\call{EnqueueAtNextSequence}(\(x\)); return \(h\).}
\step{0}{\kw{At the peer worker}, execute \(h\) in sequence and hold the staged result until delivery or discard.}
\step{0}{\kw{Test}(\(h\)): report whether a host result or an error is ready.}
\step{0}{\kw{Wait}(\(h,y\)): match the handle and output size. Wait for completion and synchronize the consumer stream.}
\step{1}{Recheck liveness, upload to \(y\) on success, and release staging after delivery.}
\step{0}{\kw{Drop}(\(h\)): discard the result. The accepted exchange retains its wire sequence.}
\end{procedure}

Every slot must issue matching collectives in the same order. A
caller rejected for insufficient credits retries the same operation
or uses its blocking peer entry point before issuing the next one.
A host completion is ready before output delivery. Wait reports the
operation's status and consumes the request after validating the
destination. A mismatched destination leaves the request available
for another wait. A zero-output Reduce participant still waits for
the status and performs no result copy.

Cancellation wakes waiters and closes the affected communicator.
An upload already in progress still targets memory owned by the old
grant. Teardown precedes reuse, which closes the race between the last
liveness check and upload completion.

\paragraph{Peer exchanges and completion.}
Let \(n\) be the group size, \(i\) a logical slot, and \(m\) the
descriptor's count in bytes. The count names one participant's
contribution in AllGather and one result shard in ReduceScatter.
Table~\ref{tab:async-collectives} gives the input and output sizes used
to stage and validate each request. Algorithm~\ref{alg:collective-exchange}
specifies when each participant can publish its host result.

\begin{paperblock}{table}
\small
\begin{tabularx}{\linewidth}{@{}lrr>{\raggedright\arraybackslash}X@{}}
\toprule
Operation & Input & Result & Exchange and local completion \\
\midrule
AllReduce & \(m\) & \(m\) & Each slot obtains the full fold. A replicated exchange
folds locally. A sharded exchange folds at shard owners and gathers the results. \\
AllGather & \(m\) & \(nm\) & Send the local contribution to every peer.
Complete when all equal-length contributions occupy their slot-ordered offsets. \\
ReduceScatter & \(nm\) & \(m\) & Send shard \(j\) to slot \(j\).
Complete when all contributions to the owned shard can be folded in slot order. \\
Broadcast & \(m\) at root & \(m\) & The root sends its tensor to each peer.
The root retains its input as its result. A non-root completes on receipt. \\
Reduce & \(m\) & \(m\) at root & Each non-root sends to the root
and completes its local exchange with an empty result. The root folds after
receiving every contribution. \\
\bottomrule
\end{tabularx}
\caption{Logical bytes per slot and host completion for the five peer
request operations. Broadcast peers supply no input tensor. Reduce
allocates an output only at its designated root.}
\label{tab:async-collectives}
\end{paperblock}

\begin{procedure}{alg:collective-exchange}{Execute the collective selected by a peer request}
\step{0}{Take the next communicator sequence \(s\). Match each frame to the operation, sequence, element type, phase and root when applicable.}
\step{0}{\kw{AllGather:} place \(x_i\) in slot \(i\)'s range. Exchange \(x_i\) with every peer and store each received \(x_j\) in slot \(j\)'s range.}
\step{0}{\kw{ReduceScatter:} exchange destination shards, retaining only the contributions to range \(i\). Fold that range in slot order.}
\step{0}{\kw{Broadcast:} the root sends its staged tensor to every peer in turn. Each other slot receives from the root.}
\step{0}{\kw{Reduce:} the root receives each contribution and folds in slot order. A non-root sends to the root and yields an empty result.}
\step{0}{\kw{AllReduce:} fold a replicated exchange, or scatter contributions, fold the owned shard, and gather all folded shards. Use Algorithm~\ref{alg:allreduce} when the blocked sum path applies.}
\step{0}{Publish the local host result after the required exchanges and fold finish. The consumer receives it through Algorithm~\ref{alg:submit}.}
\end{procedure}

The roots of Broadcast and Reduce are operation arguments within an
epoch. They have no control-plane role. AllToAll, Gather and Scatter
in the NCCL compatibility layer use grouped point-to-point exchanges.
AllToAll sends each destination its assigned segment. Gather sends
ordered contributions to one root, and Scatter distributes disjoint
root segments. The variable-length AllGather and ReduceScatter
paths used by the engine specify per-slot sizes. These paths run
outside the native request dispatcher. A request interface for them
would have to validate the byte counts and pairwise offsets before
queue admission. Functionality of the five current requests is
checked separately from the AllReduce overlap benchmark.

\paragraph{AllReduce plans and block progress.}
For \(n\) slots and \(M\) input bytes per slot, a replicated exchange
sends \((n-1)M\) bytes per slot and folds every input locally. A
scatter/gather sends \(2(n-1)M/n\) bytes per slot with balanced shards
and equal input and output widths. The committed recipe can allow
replicated exchange within a per-slot egress cap. The blocked
scatter/gather below applies to the pipelined FP16 and BF16 sum path.

\begin{procedure}{alg:allreduce}{Progress a sharded AllReduce at a shard owner}
\step{0}{Partition into disjoint shards and bind scatter buffers to their owners. Set reduced bytes \(r\gets0\) for the local shard of length \(L\).}
\step{0}{\kw{While} scatter or gather is unfinished, progress each scatter direction.}
\step{1}{\(p\gets\min_j\{\text{contiguous bytes from slot }j\}\), with the local contribution present.}
\step{1}{Set \(q\gets p\) if \(p=L\); otherwise round \(p\) down to a block boundary.}
\step{1}{\kw{While} \(r<q\), fold the next ready block in slot order and advance \(r\).}
\step{1}{For each direction with its scatter frame sent, make bytes \([0,r)\) available to gather. Receive peer ranges into their output positions.}
\step{0}{Publish the assembled host result for Algorithm~\ref{alg:submit}.}
\end{procedure}

\begin{paperblock}{figure}
  \begin{tikzpicture}[pfigure]
\node[ptitle,anchor=west] at (.38,0) {A. Submit and wait};
\node[anchor=east,text=paperSlate] at (2.65,-1.23) {Caller};
\node[anchor=east,text=paperSlate] at (2.65,-2.66) {Peer worker};
\draw[ptrack] (2.95,-1.23) -- (16.75,-1.23);
\draw[ptrack] (2.95,-2.66) -- (16.75,-2.66);
\node[pnode,minimum width=2.65cm,minimum height=.50cm] (stage) at (4.65,-1.23)
  {Reserve and stage};
\node[ptentative,minimum width=4.24cm,minimum height=.50cm] (run) at (9.42,-1.23)
  {Independent device work};
\node[pnode,minimum width=2.46cm,minimum height=.50cm] (wait) at (14.53,-1.23)
  {Wait and upload};
\node[pactivenode,minimum width=4.42cm,minimum height=.50cm] (peer) at (9.42,-2.66)
  {Ordered exchange \(s\)};
\draw[pctl] (stage.east) -- (run.west);
\draw[pctl] (run.east) -- (wait.west);
\draw[pctl] (stage.south) |- (peer.west);
\draw[pdata] (peer.east) -| (wait.south);

\node[ptitle,anchor=west] at (.38,-3.93) {B. Block pipeline at one shard owner};
\foreach \y/\rowname in {-5.19/Receive,-6.24/Reduce,-7.29/Gather} {
  \node[anchor=east,text=paperSlate] at (2.65,\y) {\rowname};
  \draw[ptrack] (2.95,\y) -- (16.75,\y);
}
\draw[pactivenode] (3.20,-5.55) rectangle (7.06,-4.83);
\node[psmall] at (5.13,-5.19) {All peers, block 0};
\draw[pactivenode] (7.16,-5.55) rectangle (13.58,-4.83);
\node[psmall] at (10.37,-5.19) {All peers, block 1};
\draw[pnode] (7.30,-6.60) rectangle (9.45,-5.88);
\node[psmall] at (8.38,-6.24) {Fold 0};
\draw[pnode] (13.68,-6.60) rectangle (15.05,-5.88);
\node[psmall] at (14.36,-6.24) {Fold 1};
\draw[pactivenode] (9.70,-7.65) rectangle (12.01,-6.93);
\node[psmall] at (10.85,-7.29) {Send 0};
\draw[pactivenode] (15.18,-7.65) rectangle (16.66,-6.93);
\node[psmall] at (15.92,-7.29) {Send 1};
\draw[pctl] (7.04,-5.55) -- (7.45,-5.87);
\draw[pdata] (9.41,-6.60) -- (9.78,-6.92);
\draw[pctl] (13.55,-5.55) -- (13.81,-5.87);
\draw[pdata] (15.01,-6.60) -- (15.33,-6.92);
\draw[pctl] (3.02,-8.32) -- node[below,psmall,text=paperSlate] {Time} (16.61,-8.32);
\end{tikzpicture}
  \caption{Caller work overlaps the peer exchange between submit and
  wait. At a shard owner, the contribution prefix from all peers
  determines what can be reduced and sent. Later blocks can still be
  arriving when the first block enters gather.}
  \label{fig:async}
\end{paperblock}

\paragraph{Independent GPU tiles.}
The prefix rule above uses an ordered request queue. An opt-in tile
engine instead claims an unused peer wire for one communicator
version. Peers register increasing operation and tile keys with
matching contributor and consumer sets. Registration reserves space;
it does not order completion. A contributor queues a readback behind
its producer on the originating device stream. The host polls each
readback event and sends any ready tile for which the consumer has
advertised a credit. An unfinished tile neither sends a data frame
nor occupies a transport head slot. A consumer can enqueue the
matching upload and then launch a kernel on that same stream without
waiting on the host. A reduction still needs all its own contributions.

Revoke serializes with posting a copy and blocks new posts. Queued
DMA keeps its pinned buffer until the corresponding event completes,
even if the host discards the logical result. Returning those buffers
does not itself authorize accelerator reuse; the group still needs
verified teardown before grant release.

\section{Runtime integration and verification}
\label{app:checks}

\subsection{Deployment and execution paths}

The vLLM integration launches the committed partition. Its native
aggregate ingress selects a cached version for each attempt. The
integration maps engine-local slots to up to six communication
scopes in a version. vLLM retains CPU process
coordination, batching, model state, and KV ownership. Cross-vendor
transport stages tensors in host memory with CUDA, ROCm, CANN, and
HGGC adapters. TCP is the default. An optional RDMA path uses
registered host buffers and retains TCP for control. Two processes
on one host verified AllReduce and AllGather over a physical RDMA
adapter. We have not found a usable cross-host RoCE pair.
An opt-in HIP VMM provider builds against ROCm, but we have not
qualified its device execution or measured it against RCCL.

The Rust group client tries the preferred voter, then the remaining
voters in identity order, using the same operation ID. It returns the
list of contacts tried and the first applied result, including a
rejection. The final contact identifies the responding voter. A
separate observer reads the active set. A successful report can leave
the group without an active version until the new engine is ready.

For a single pipeline or tensor axis, the vLLM loader checks the
rebuild receipt against the epoch, reservations, ordered device list,
local rank and parallel degree. It rejects a changed fence even if the
physical placement is unchanged. The launcher distributes this receipt
and starts new processes; the loader assumes a trusted launcher.
The native communication library discovers voters, publishes each
worker's endpoint, connects according to the logical order, and
acknowledges readiness. Our matched coordinator comparison instead
uses the same endpoint adapter for both systems.

The controlled Transformers runner can advance ready operations
independently, with request-local KV dependencies. The controlled vLLM
path for DeepSeek keeps two decode rows separately addressable on the
last PP hop. A host-side TP vote selects a row both ranks can run. The
output rank returns its sampled token, request ID, and index on the
worker queue. The engine checks cancellation and publishes the token
once. A reserved worker slot can admit that request's next step using
its new token and KV position. When both terminal activations arrive,
the ranks can run its forward before the older row and retain the result
for the original RPC, preserving worker reply order.
Separate CUDA, CANN, and HGGC device tests exercise independent progress,
including native two-way tiles across PPU and NVIDIA hosts.

\subsection{Protocol and device checks}

The Rust regression exhausts legal communicator geometries through
64 workers and checks subgroup membership and slot order. A
16-participant TCP test exchanges independently tagged values on all
six scopes of a single epoch with TP2, PP2, DP2, PCP2, DCP4, and EP8.

Finite TLA+ models~\cite{specifying-systems} check three boundaries.
A successor requires its members to agree on the manifest. The ingress
model checks that a stale route cannot bypass a closed gate, that a
normal admission cannot dispatch to a different version, and that a
lost response does not permit duplicate admission. The model does not
cover restoration inside the executor. TLC explored 11,942 states for
overlapping admission and 4,498 for close-before-publish. Mutations
recover counterexamples for reintroducing a control read during a
partition, omitting version or gate checks, retrying an ambiguous
attempt, publishing a strict switch early, and releasing on suspicion.
Collective models check sequencing and reduced prefixes, and expose a
late upload after premature device reuse.
The GPU tile model explored 1,014 distinct states. It checks that
observed events match their tile, that a consumer starts after the
upload, and that cancellation cannot release live DMA storage.
Seven faulty variants violate these checks or reintroduce head-of-line
blocking. A separate reachability check finds an execution in which a
later kernel starts while the earlier readback is pending. The model
abstracts CUDA stream ordering and does not establish TCP liveness.

The continuation models check that an unretired batch retains credit,
both ranks receive the matching input for the next KV position, and the
ordinary RPC consumes the result without repeating the write. TLC
explored 48 states for credit and 43 for terminal execution; the latter
admits completion before the older row retires.

A separate two-bank model explored 7,169 states. It distinguishes
releasing a DMA credit from releasing an input bank still read by
a queued or running graph. The model admits two later replays on
the same bank while an earlier readback stays blocked. Reusing a
bank on DMA completion alone, accepting a stale event, or queuing
new graph work after revocation violates its invariants.

Loopback HTTP checks exercise cached admission while the watcher is
blocked, rejection by the old gate followed by a successor admission,
and an ambiguous POST outcome. Deployment checks exercise the vLLM
middleware's drain and require process-group exit before grant return.
These tests do not measure accelerator performance.

Twenty Rust execution traces project runtime events into TLC checks
for sequence, dependency, and grant invariants. These checks apply to
the recorded histories, not all Rust executions. The persistence test
retains the initial vote through recovery probes, WAL compaction,
and restart. A separate recovery test preserves a fast decision's
sequence and dependencies despite a surviving conflicting vote.
Under a simulated partition, two replicas apply one decision while
the isolated replica applies none. After healing all three have
applied the same decision once.

In a seven-process TCP test, the same four available voters install
two successive configurations (seven to six to five) and restart
from their WAL checkpoints. Two stale processes recover retirement
certificates and refuse a second restart. A surviving stale voter
replays both cuts and contributes to a new operation that all five
final voters apply once. The observed trace checks those transitions;
it does not cover arbitrary histories of voter additions and removals.

TCP controller traces cover clock steps and overlapping activations
that publish a complete active set while holding old grants. In the
PCI fixture a replacement obtains a higher fence after release and
rejects late reports against the old grant. An injected uncorrectable
device error leaves the neighboring group able to complete a
collective. Device stream semantics remain a runtime assumption.

\section{Service recovery and device reuse}
\label{app:recovery}

These experiments measure when a successor can serve new work,
when old devices can be reassigned and whether unrelated groups
keep running. Device-seconds count active, standby, preparation and
drain ownership.

\subsection{Rebuilding without the original rank zero}
\label{sec:rankless-cold}

We ran the original BF16 Qwen3.5-35B-A3B on two independent
pipelines. Each used one NVIDIA Blackwell device and one PPU,
with 20 layers per stage. Once both pipelines had emitted tokens,
we killed the rank-zero worker on the PPU in pipeline A. We kept
the host and supervisor alive. A's version 2 needed its old second
stage, so no standby could reserve the full pair. We closed both
old processes, checked their exit receipts and sampled each device
twice at least 0.5\,s apart before returning its grant.

The Blackwell device kept its UUID and host-local ordinal. A new
process on that device took rank zero with its fence raised from
one to two. A different PPU took rank one. We checked the first
24-token greedy reply against the pre-fault pipeline and repeated
the request. We also checked B's 256-token stream across injection,
its process start times and a separate 16-token probe after A's
return. B's stream need not span the entire reload.

\paragraph{What a fixed process group can do.}
Our fixed-rank control exchanges addresses and tickets by Gloo rank
and uses the same inter-vendor TCP payload path. An external supervisor
retains the grant and admission checks and launches a fresh process
group. Its first matching reply took 42.532\,s from injection.
With native \system{} join and watch, the controller observed A
revoked without submitting a failure report. The rebuilt group
returned a matching reply in 42.742\,s. Both runs lost the interrupted
stream. These single starts establish that both deployments can
change the root by relaunching. Neither preserves a live communicator
or the interrupted request's KV state.

\paragraph{Losing the original control contact.}
In six independent starts we confirmed worker exit and then stopped
the voter that had handled writes, before submitting the fault report.
The three durable replicas ran on the Blackwell host. We checked the
etcd role immediately before termination. The surviving etcd endpoint
could forward writes; the \system{} client retried the preferred
contact and returned the responding voter's identity. Both arms used
the same endpoint adapter, TCP payload and version checks. A distinct
surviving replica supplied the ordered or linearizable route read.

\begin{paperblock}{table}
\small
\begin{tabular}{@{}lrrrr@{}}
\toprule
Stopped contact & Write (ms) & Readback (ms) & Prepare (s) & Reply (s) \\
\midrule
etcd leader & 1580.47 & 1581.57 & 39.56 & 46.92 \\
\system{} voter & 28.16 & 56.26 & 39.71 & 45.87 \\
etcd follower & 1.96 & 2.67 & 39.78 & 45.54 \\
etcd follower & 2.27 & 3.09 & 39.49 & 45.24 \\
\system{} voter & 27.98 & 55.21 & 39.50 & 45.64 \\
etcd leader & 2105.01 & 2106.11 & 39.96 & 47.76 \\
\bottomrule
\end{tabular}
\caption{Cold replacement in execution order. Write and Readback both
start at report submission. Readback ends when A has no active route.
Prepare runs from receipt of the new grants to readiness. Reply runs
from the worker termination request through the first matching reply.}
\label{tab:lost-contact}
\end{paperblock}

The etcd leader changed in both leader trials and stayed in place
in both follower trials. The leader trials required four and five
write attempts, respectively. The \system{} voter change avoided
that delay, but its CLI write and read cost more than the surviving
etcd path with an unchanged leader. These timings include client
overhead and use a debug build of the \system{} node. They measure
neither an in-flight write with a lost reply nor a host partition.
All six replacement pipelines matched their references, and all six
independent streams matched with the original processes. No interrupted
stream resumed.

\paragraph{From pipeline stages to tensor shards.}
We changed the requested degree to two in a separate \system{}
voter-loss trial. The first attempt failed during initialization:
the auxiliary expert group used a local rendezvous across hosts.
We changed that group to exchange peer addresses over its CPU process
group. The tensor group used the versioned endpoint adapter. In the
new start, the former second stage took tensor slot zero, and the
replacement PPU took slot one. The first 24 tokens matched the
pipeline reference and a second request matched the first. The
old stream stopped after four tokens.

The tensor group took 41.982\,s from reservation to readiness and
49.671\,s from injection through a matching reply. Summing both
grant lifetimes through teardown gives 110.504 device-seconds,
compared with 100.456 and 100.513 for the two \system{} pipeline
replacements. These totals include the post-recovery probes.
Blackwell and the PPU reported 35,126 and 34,732\,MiB used at
readiness, respectively. This single prompt checks a change of
parallel axis, not numerical equivalence across layouts in general.

\paragraph{Independent progress and conflicts.}
In a separate control experiment we withheld one acknowledgement
from A's next epoch. B changed epochs while A retained its old route.
We reversed the groups and repeated both orders with each coordinator.
Two proposals then competed for one device. Exactly one acquired it
in each of the four races. These tests used three durable voters
and supplied readiness records, without inference workers.

\subsection{Recovery under an equal device budget}

With original BF16 Qwen3.8-27B on six devices, each arm runs two
serving TP2 groups and one prewarmed successor. The NCCL arm uses a
deployment coordinator to install the successor route. In the 60\,s
BurstGPT replay~\cite{burstgpt}, 27 of 30 post-trigger requests finish
in-window; all 30 eventually meet the 1\,s TTFT and 40\,ms mean TPOT
targets. The healthy group's 256-token stream matches its own
no-fault reference in every trial. Planned cutover lets the incumbent
drain; process exit interrupts its stream in both implementations.
An independent exit pair uses the same device assignment in both arms
and gates successor admission on the same process-exit evidence.

\begin{paperblock}{table}
\small
\begin{tabular}{@{}llrrrr@{}}
\toprule
Scenario & Path & Goodput & First response & Both old devices idle & Device time \\
 & & (tok/s) & (s) & (s) & (device-s) \\
\midrule
Planned & NCCL & 49.60 & 1.179 & 7.500 & 255.00 \\
 & \system{} & 49.53 & 1.265 & 8.029 & 256.06 \\
Worker exit & NCCL & 49.62 & 1.409 & $>63.38$ & 303.51 \\
 & \system{} & 49.52 & 1.283 & 3.311 & 246.62 \\
Exit repeat & NCCL & 49.68 & 1.415 & $>63.42$ & 303.48 \\
 & \system{} & 49.55 & 1.446 & 3.489 & 246.98 \\
\bottomrule
\end{tabular}
\caption{Same-budget recovery. Times start at the trigger. Goodput
counts tokens delivered within 60\,s from requests that eventually meet
both latency targets. A lower bound means the pair was not confirmed
idle by the sampling cutoff; unconfirmed devices are charged through
the measurement window.}
\label{tab:qwen-warm-standby}
\end{paperblock}

Goodput and time to the successor's first complete response are similar
across arms (Table~\ref{tab:qwen-warm-standby}). In both exit pairs,
one NCCL device still reports full utilization at cutoff despite low
memory use and no visible device process. This is an unconfirmed idle
time on the tested host, not evidence of ongoing computation. In the
repeat, \system{} returns both grants 9\,ms after confirming both
devices idle. Healthy-stream continuity does not establish recovery of
the interrupted request's generation state.

\paragraph{Route-only comparison.}
In four original-weight Qwen3.5-35B-A3B starts on three Blackwell
devices, both arms used native vLLM and a warm successor.
We changed only the route coordinator: three durable etcd
members~\cite{etcd-transactions} or three durable \system{} voters,
colocated on the serving host.
All post-fault background requests completed and both coordinators
rejected stale updates. At 1\,s TTFT and 40\,ms TPOT, goodput was
59.22--59.57 tokens/s with etcd and 59.07--59.22 with \system{}.
The healthy streams all delivered 256 tokens, but each diverged
from its solo reference. Two no-fault mixed replays on the healthy
device also diverged from their solo references. This comparison
measures route coordination; the native engines do not consume
\system{} device grants.

One planned pair on the same budget let both old streams drain
with exact outputs. The old devices were confirmed idle about
8\,s after triggering the cutover in both arms. All post-cutover
background requests completed; the healthy stream matched its solo
reference in one of the two arms.

\paragraph{Publication and device reuse.}
To test the grant checks independently of model execution, we ran
one CUDA worker per group on three Blackwell devices. Each worker
checked its exact grant and acknowledged the committed endpoint
manifest. We used the vLLM admission middleware and process supervisor
with integer reductions in place of inference. For each three-member
coordinator, we ran one atomic and one two-commit transition. We
disconnected the old worker's TCP observation channel, kept its HTTP
endpoint reachable, and reported a transport fault. We paused the
writer after its first commit. A reader on another replica found the
ready successor in both atomic runs and no active version in either
two-commit run. The pause exposes a reachable state, not the duration
of an outage.

In all four runs, the successor returned a result before the old
worker stopped. With compatible layouts on disjoint devices, the
isolated worker still accepted a matching old-version request. It
rejected new work after refreshing its state and closing its gate.
Three attempts per run to reserve its device failed, the first while
a CUDA event was pending. After the supervisor confirmed process exit
and two device samples showed quiescence, we returned the grant.
A new group reused that device with a higher fence and completed a
reduction despite a late fault report and duplicate release for the
old grant. The independent stream delivered every frame in order
through reuse.

\paragraph{From a pipeline failure to reuse of both devices.}
We ran the original BF16 Qwen3.5-35B-A3B on three disjoint pipelines:
the active A1, independent B1, and warm standby A2. Each split 40 layers
evenly between one NVIDIA Blackwell device and one PPU, with TP1.
We used synchronous vLLM execution after a CUDA assertion during
qualification with the V2 model runner. Both arms used the same TCP
transport, local admission middleware, and adapter that checks both
grants against the committed manifest before connecting the peers.
Each start used fresh engines and three durable coordinator processes
on the NVIDIA host. One writer submitted a \system{} group transition
or an etcd conditional write over the full grant and route state.

Once A1 and B1 were streaming, we killed A1's PPU worker, confirmed
its exit, and reported a transport fault against its grant. The same
commit revoked A1 and activated A2. The ingress read the new route
from a different replica before issuing eight new 24-token requests
at 1.5\,s intervals. Each start first ran this schedule directly on A2
with both other pipelines generating, without a fault. From reservation
to injection, A2 cost 117.50--119.19 device-s including this calibration.

\begin{paperblock}{table}
\small
\begin{tabular}{@{}lrrrrrr@{}}
\toprule
Coordinator & Report to & \multicolumn{4}{c}{Seconds from injection} & Old pair \\
\cmidrule(lr){3-6}
in run order & route (ms) & Token & Reply & Return & Reuse & (device-s) \\
\midrule
etcd      &  4.03 & 0.630 & 1.824 & 13.69 & 55.34 & 27.37 \\
\system{} & 54.20 & 0.582 & 1.802 & 13.84 & 56.18 & 27.57 \\
\system{} & 52.22 & 0.559 & 1.782 & 13.90 & 55.74 & 27.69 \\
etcd      &  3.60 & 0.507 & 1.702 & 13.51 & 55.20 & 27.02 \\
\bottomrule
\end{tabular}
\caption{35B pipeline recovery. The report-to-route interval starts
after confirming worker exit. Token and Reply mark A2's first token
and first complete matching response. Return marks the last A1 grant
release, and Reuse the first matching 32-token reply on the original
pair. We charge each old device from injection to its own release.}
\label{tab:hetero-reuse}
\end{paperblock}

All 32 new responses matched their no-fault token IDs and finished
before the first old grant returned (Table~\ref{tab:hetero-reuse}).
In each wave, 0/8 requests met the 1\,s TTFT and 40\,ms mean TPOT
target; 8/8 met the 4\,s and 100\,ms target.
Post-fault TTFT from planned arrival was 72--94\,ms, but mean TPOT
was 50.8--54.2\,ms. Counting matching responses at the looser target
from first scheduled arrival to last completion gave 16.32--16.35
tokens/s. This rate reflects the offered load. The 256 tokens from
B1 matched its reference in every start. Its longest gap between
tokens was 54--70\,ms per run versus 58--71\,ms in calibration.
A1 delivered four tokens. We counted the request as failed without retry.

We requested teardown without waiting for A1's HTTP connection to
close. The client saw the interruption after 10.53--10.60\,s. After
collecting the first supervisor's stop receipt and observing the
client error, we delayed fetching the second receipt by 2\,s. This
interval, including control calls, accounted for 4.02--4.07 device-s.
Six or seven new responses had already finished before the delay began.
Before release, each device had to pass two idle checks at least
0.5\,s apart: no compute or graphics processes, zero reported
utilization, and memory use below 64\,MiB on Blackwell or 128\,MiB
on the PPU. Reservations failed immediately after cutover, during the
delay, and after only one grant had returned. A new group C1 acquired
both devices with fences raised from one to two. Each coordinator
rejected the stale A1 reports. Duplicate releases left C1 active.
Its first matching reply took 41.65--42.26\,s from reservation,
including 39.68--40.16\,s to reach readiness. The original B1
stream had ended by then. A separate 16-token probe on B1 matched
after reuse.

\paragraph{Rebuild without spare devices.}
With a 7B model and a 7,168-token prompt, we withdraw one device from
TP2$\times$PP2 and start TP1$\times$PP3 on the three survivors. Across
two starts per arm, the first complete successor response takes
27.68--33.68\,s with \system{} and 33.62\,s with NCCL plus a local
coordinator. The new layout matches across transports but differs from
the old layout on the tested prompt. All four runs preserve the
independent stream; its group's TTFT p95 is 2.00--2.15\,s with
\system{} and 0.39\,s with the NCCL coordinator. By contrast, an NCCL
communicator-only test reaches its first correct collective in a
median 160.52\,ms for 2-to-4 grow and 23.89\,ms for 4-to-2 shrink.
Those clocks exclude engine rebuild and inference.

\paragraph{Bridge reuse.}
We compared three policies in six planned TP2-to-TP4 runs with
Qwen3.8-27B on six devices. The two bridge policies used a prewarmed
group to accept requests while the original devices drained.
\system{} with the bridge completed all 60 replay requests in each
run; leaving the standby parked completed 43. A native NCCL bridge
also completed all 60. The cross-backend comparison is not a
numerically matched goodput result: only 28/60 and 29/60 full
outputs agreed. The result measures route availability during
planned reuse. It does not establish recovery for the failed group's
in-flight state.

\subsection{Control-plane costs}

An earlier single-device 7B experiment compared a polling-cache
prototype with ordered reads at the same stable layout. At 32 requests/s,
TTFT p95 was 65.21--65.63\,ms with the cache and 88.96--90.95\,ms with
ordered reads, across two starts per arm. This comparison motivates
removing reads from dispatch; its cached arm measured no rollout or
partition and used an earlier implementation.

Across three physical voter hosts, clients issue 24 ordered observations
per group in waves around one switch to a ready successor. We use
synthetic device grants so the timings measure only control work.
Table~\ref{tab:physical-voter-scale} separates confirmation, visibility,
and the time to finish a full switch wave. An independent loopback
sweep at 128 groups raises query p95 from 157--162\,ms with three
voters to 209--212\,ms with seven; those results do not measure
the cost of adding physical sites.

\begin{paperblock}{table}
\small
\begin{tabular}{@{}rrrr@{}}
\toprule
Groups & Confirm p95 (ms) & Visible p95 (ms) & Full switch wave (ms) \\
\midrule
1 & 0.81--1.42 & 7.47--8.02 & 6.84--7.20 \\
16 & 8.76--9.47 & 24.59--26.23 & 26.16--28.84 \\
128 & 43.20--59.25 & 535.44--604.39 & 162.07--170.48 \\
\bottomrule
\end{tabular}
\caption{Three physical voters, two independent starts per group count.
Visibility is the time until the client can read the applied observation.
The switch-wave clock covers completion of the entire batch of switches.}
\label{tab:physical-voter-scale}
\end{paperblock}

We also compare WAL recovery with and without streaming compression.
Three locally connected voter processes each apply 40,913 instances
in about 120\,s. In one start per arm, compression cuts restart peak
memory from 981 to 555\,MiB, while readback takes 1.60 rather than
1.19\,s and submission-to-confirmation p95 increases from 16.6 to
18.5\,ms. The last WAL is about 3\% larger with compression because
it retains a longer uncompressed tail at stop, despite a smaller
published checkpoint. This test retains decision history and does not
establish a bound on long-run storage.

\subsection{Interpreting the recovery controls}

\paragraph{What changes when ranks expire.}
An external supervisor can assign new ranks after a restart. The
distinction is who checks the assignment: \system{} voters derive
the next slot list from the retired grants and the proposed spare.
The launcher still chooses the spare and parallel degree, supervises
exit, and starts processes. Our cold experiment replaces one worker
on the same host and requires the old owners to return their grants.
It does not recover from losing a supervisor that holds the only
evidence of shutdown.

\paragraph{When to release a device.}
The first complete response from a warm successor says little about
when the old devices can be reassigned. In the repeated 27B exit pair,
both successors responded within 1.45\,s. Confirming idle took 3.49\,s
for \system{} and exceeded the observation window for one NCCL device.
An inconclusive sample leaves the device charged to the old group.

\paragraph{What the baselines isolate.}
In the single-host 35B routing experiment, both three-member
coordinators preserved the independent stream and rejected stale
route updates. Mixed batches diverged from solo generation even
without a fault.
Those engines did not consume device grants. The CUDA workers did:
both coordinators kept a route visible with one atomic update, and
both exposed a gap with two commits. This result depends on the
update boundary. In the Blackwell--PPU pipelines, both implementations
checked grants and reused the original pair. The etcd adapter exposed
the new route sooner after the report. The observed intervals include
the write and an independent read with the deployed binaries. Confirming
the injected exit alone took 422--544\,ms before the report. Two starts
per coordinator do not establish a service-time advantage. We delayed
the read of a stop receipt, not the worker's exit. Losing the host
could leave the devices unavailable indefinitely.

\paragraph{What the contract covers.}
In a trusted cluster, an ingress may continue to route to a known,
reachable native engine while control is unavailable. The local gate,
not the cached route, authorizes an attempt. Installing a new layout
still needs a live quorum. Revoking a grant does not stop a launched
kernel: the deployment layer must confirm teardown before returning
devices for reuse. A grant carries no model state. Only protected
steps have a separate copy from which to reconstruct lost pages.
The 32B prefill/decode comparison measures prompt handoff and page
reclamation. A layout can preserve availability while changing
floating-point reduction order, so we separate per-layout output
checks from cross-layout token equality.

\section{Transport, placement and serving experiments}
\label{app:transport}

These experiments test the data path and scheduling decisions
separately from worker recovery. We report deadline hits as request
counts and token goodput as output tokens per second from requests
meeting both latency targets.

\subsection{Steady-state transport cost}

We ran original BF16 Qwen3.8-27B on four NVIDIA Blackwell devices in
one NUMA domain. Both paths use the same vLLM build, eager prefill,
CUDA Graph decode, and 16 closed-loop clients. Each path starts twice
in reverse pair order. The short load uses 128-token prompts; the
mixed load ranges from 128 to 7,168 tokens. The SLO is 1\,s TTFT and
40\,ms mean TPOT.

\begin{paperblock}{table}
\small
\begin{tabular}{@{}llrrrr@{}}
\toprule
Load & Path & Output & Goodput & TTFT p95 & TPOT p95 \\
 & & (tok/s) & (tok/s) & (ms) & (ms) \\
\midrule
Short & NCCL & 604.6 & 604.6 & 312.0 & 25.7 \\
 & \system{} & 573.0 & 573.0 & 372.6 & 27.1 \\
Mixed & NCCL & 284.4 & 0 & 1,445.0 & 57.0 \\
 & \system{} & 260.8 & 0 & 1,590.8 & 61.5 \\
\bottomrule
\end{tabular}
\caption{Same-host TP4 with two independent starts per path. Entries
are the medians of per-run metrics.}
\label{tab:tp4-steady}
\end{paperblock}

For a 7,168-token prompt that diverged at the first generated token
under load, we replayed the prompt with identical step schedules. On a
single-request batch, the top two tokens exchange rank between the two
paths with a log-probability gap of 0.03125. Replacing NCCL's reduction
with NCCL AllGather and slot-ordered FP32 accumulation reproduces
\system{}'s token and full 128-token output. In a fixed 16-request mixed
batch, this ordered reference matches \system{} on 16/16 outputs;
default NCCL matches 13/16. These controls isolate a reduction-dependent
first divergence. They do not attribute every mismatch in the HTTP
replay, whose batches can differ.

On two Huawei Ascend devices, we compared two independent starts per
path for in-place BF16 AllReduce. With HCCL explicitly configured for
AIV-only execution through the communicator options~\cite{hcclcommunicatoroptions},
all paths passed elementwise validation from
16\,KiB to 64\,MiB. At 16\,KiB, \system{} VMM took 29--39\,\(\mu\)s
versus 60--61\,\(\mu\)s for HCCL. At 8--64\,MiB, paired median
latencies differed by at most 2.3\%. Host staging at 40\,MiB was
3.14--3.21$\times$ slower than VMM. Default HCCL did not complete the
sweep, so the comparison applies to the explicit AIV-only mode.

Across two hosts, an NVIDIA Ampere--Blackwell pair ran matched
BF16 AllReduce over TCP. For 64\,MiB inputs, four Plait stripes
delivered 1,052--1,053\,MiB/s per rank, versus 575--586\,MiB/s
with one stripe and 3,833--4,146\,MiB/s with tuned NCCL sockets.
Each peer verified every output element. A separate duplex TCP
scan reached 5,295\,MiB/s per direction in its fastest window, but
did not establish a reproducible plateau. These are routed TCP
measurements, not RDMA saturation or physical link rate.

Across three heterogeneous TCP routes, asynchronous versus blocking
AllReduce and AllGather stayed within 1.1\% of parity in median elapsed
time when running communication alone. With matched independent matrix
multiplication, asynchronous execution gave median speedups of
1.18--1.62$\times$. This measures overlap with work that can run in
parallel, not an improvement in raw transport speed.

\subsection{GPU tile progress under a stalled producer}
\label{sec:tile-evaluation}

We isolated queue ordering using one communicator, three 4\,KiB Int32
sum tiles, and 1\,MiB of communication staging per device. A CUDA
kernel holds one producer stream behind a gate for 30\,ms; two
independent consumers check a sibling tile and a later operation.
We compared ordinary asynchronous FIFO, FIFO split at the same tile
size, and event-driven tiles, using TCP loopback and five fresh
communicator starts per arm on each of two same-architecture pairs.
Both FIFO controls ran the later kernel after the gate, with medians
of 30.49--30.91\,ms across NVIDIA Blackwell and Ampere. With tiles, the
sibling and later kernels completed before the gate in every trial;
their medians were 0.264 and 0.358\,ms on Blackwell, and 0.495 and
0.752\,ms on Ampere. Both devices matched the integer reference.
Separate cancellation tests held source readback and destination
upload in flight; the staging credit stayed reserved until DMA ended.

\paragraph{Cross-vendor device events.}
We held a Huawei Ascend producer stream for 120\,ms and ran the
consumer on NVIDIA Ampere over TCP. All three paths used the same
three 4\,KiB blocks and 1\,MiB communication staging cap per endpoint.
The later GPU kernel finished in 27.3 and 31.4\,ms with independent
tiles, and in 134.6--137.5\,ms across the four FIFO starts. In both
tile starts the producer received confirmation before opening its gate.
The consumer checked every output and kernel marker. This experiment
isolates device and wire progress; it does not run an LLM scheduler.
The Ascend cancellation regression separately held source readback
and destination upload. In both cases cancellation returned while
DMA was blocked, and the pinned staging credit stayed charged until
the corresponding DMA finished.

\paragraph{Cross-vendor LLM service.}
With original BF16 Qwen3.5-35B-A3B, we ran vLLM PP2 on the same
vendor pair, with 8 layers on Ampere and 32 on Ascend. Two disjoint
60-second BurstGPT slices used reverse-order pairs of independent
starts. Both arms used the same batching policy; only the activation
transport changed. \system{} delivered 40.4--45.3 output tokens/s
versus 31.6--36.7 with Gloo. No request qualified at 1\,s TTFT and
40\,ms TPOT. At 4\,s and 100\,ms both paths peaked at 7.25 qualified
tokens/s. All fixed probes matched exactly; only 11--12 output
sequences per pair matched in the dynamic replays, with similar
variation across restarts of the same path. These runs compare serving
paths, not independent tile execution under a fixed batch schedule.

We held native CUDA and ACL graphs, receive order, and the 2\,GiB
KV cache budget fixed and ran four independent starts on each slice
(Table~\ref{tab:qwen-graph-payload}). All requests completed. Plait
reduced decode time and improved goodput in all four paired comparisons.
On slice C it increased first-token p95: 1.18--1.82\,s versus
0.85--1.03\,s with Gloo. Fixed probes matched 12/12; dynamic
sequences matched 11--13 of 28 on B and 16--17 of 38 on C. These
comparisons isolate the transport path, not FIFO order or batching.

\begin{paperblock}{table}
\small
\begin{tabular}{@{}llrr@{}}
\toprule
Slice & Path & 1\,s / 40\,ms & 4\,s / 100\,ms \\
\midrule
B (28 requests) & Plait & 19.53--24.88 & 55.25--56.15 \\
                & Gloo & 0 & 45.68--50.13 \\
C (38 requests) & Plait & 3.47--4.00 & 74.43--77.42 \\
                & Gloo & 0--1.27 & 16.08--69.82 \\
\bottomrule
\end{tabular}
\caption{Graph-matched Qwen3.5-35B-A3B goodput in tokens/s.
Columns give TTFT and TPOT targets. Ranges span two independent
starts per path, not confidence intervals.}
\label{tab:qwen-graph-payload}
\end{paperblock}

In a separate four-start comparison on slice B, native CUDA and ACL
graphs and the Plait metadata path were enabled in both arms. We
changed only whether the next stage deferred its activation receive
until after preparing its independent inputs. The deferred path
lowered TPOT p95 from 67.8--70.3 to 59.5--64.7\,ms. All requests
qualified at 4\,s and 100\,ms in all four runs, with overlapping
goodput ranges. At 1\,s and 40\,ms, deferral reduced goodput in both
pairs (12.15 and 23.73 versus 17.00 and 29.62 tokens/s). This tests
receiver preparation overlap, not independent tile scheduling.

In two profiled replays of the deferred path, we matched the two
BF16 transfers per forward on a single payload lane. For batches
containing a multi-token request, the producer stream wait p95 was
48.58--49.05\,ms, but writer queue p95 ranged from 0.031 to
12.06\,ms. One-token-per-request batches had writer queue p95
below 0.025\,ms in both runs. The second run also joined 2,521
batch identities across the workers. These local intervals identify
where activations wait; they do not measure what a different schedule
could recover.

\paragraph{Transport ordering with a fixed model schedule.}
We also ran the original BF16 Qwen3.5-35B-A3B weights on two Blackwell
devices with a 20/20 layer split and request-local recurrent and KV
state. We held the eight-request schedule, producer delay, and 1\,MiB
staging cap fixed. In six reverse-order starts, every output matched
the single-device reference. Independent tiles let 20 and 23 later
forwards finish before an earlier activation receive was submitted;
neither FIFO did. Tiles drained in 6.09--6.30\,s versus
6.80--7.00\,s for split FIFO and 7.10--7.62\,s for whole FIFO.
Mean-TPOT p95 improved, but the largest per-request token gaps did
not improve in both pairs. No request met the strict SLO. This is a
controlled model replay, separate from the vLLM serving comparison.

On two Blackwell devices, a controlled Transformers PP2 replay with
original BF16 Qwen3-32B weights compared the same three paths at a
1\,MiB staging cap. We held the 44/20 layer split, eight-request
schedule, and injected producer delay fixed. All eight outputs matched
the single-device reference in each of six starts. Neither FIFO nor
tiles met the 1\,s and 40\,ms targets. The tile runs used 11.31--11.32
device-s until drain, compared with 9.96--10.04 for the FIFO paths.
Removing a dependency in the device microbenchmark did not make this
larger replay faster.

Removing an intermediate allocation and copy at upload did not
consistently improve drain time. Letting each progress call advance
multiple ready frames, with bounded work, reduced tile drain time
from 5.67--5.77\,s to 5.05--5.08\,s across two reverse-order pairs.
One same-campaign split FIFO start drained in 5.02\,s. All five starts
matched the reference, and none met the strict latency targets.
In these profiles, no later consumer finished before an earlier
activation receive was submitted. Completion order alone does not
establish bypass: it also differed from issue order in split FIFO.

We repeated the six-start comparison with stronger producer skew
(500 million device sleep cycles on selected forwards) and the bounded
progress implementation. All eight outputs matched in every start.
In the two tile starts, 15 and 17 later forwards finished before an
earlier activation receive was submitted; neither FIFO showed this
ordering. For one pair of independent requests, the later consumer
finished about 97\,ms before the older receive submission in both tile
starts. Tiles drained in 6.18\,s versus 6.31--6.34\,s for split FIFO,
but increased mean-TPOT p95 from 411--415 to 434\,ms and the p95 of
per-request maximum inter-token gaps from 629 to 849\,ms. No request
met the strict latency targets. Bypass can reduce makespan while
worsening the service tail.

We separated producer compute from transport admission without
increasing the four-operation application window or changing wire
registration order. In six further starts on the same layer split
and injected schedule, early launch cut drain time by 8.0--8.6\%
versus split FIFO. The p95 of per-request maximum token gaps fell
from 844\,ms with coupled tiles to 581\,ms, below the split FIFO
range of 623--624\,ms. In both early-launch starts, 16 later forwards
completed before an earlier receive was submitted. All eight outputs
matched the reference in every start; none met both latency targets.
Without injected delay, six otherwise matched starts showed no
bypass. Early launch and split FIFO drained in 4.94 and 4.96\,s,
respectively, with mean-TPOT p95 of 328--329\,ms across both paths.
All outputs matched; no request met both latency targets.

Six starts across Blackwell and Ampere with the earlier runtime
matched all eight outputs across transports in that layout, but
only five matched the single-device Blackwell reference. Tile drain
times were 5.66 and 7.97\,s versus 5.86 and 6.06\,s for split FIFO.
We did not observe a consistent gain on this route.

\subsection{Heterogeneous model execution}

\paragraph{Pipeline, data, and expert parallelism.}
We ran original BF16 Qwen3.5-35B-A3B on four devices across NVIDIA
Blackwell and PPU, using PP2$\times$DP2 with two-way expert parallelism.
We traced the AllGather and ReduceScatter calls that dispatch expert
inputs and combine outputs. Each ingress completed six requests and
matched its PPU reference token for token. Both hosts returned their
devices and the group retired. In a separate comparison that varied
only the expert communication path, \system{} and Gloo agreed on all
24 outputs at each fixed concurrency (four and eight), but on only
16 of 30 in a BurstGPT replay. No request met both 4\,s TTFT and
100\,ms mean TPOT on either path.

In a separate subgroup mapping test, a two-layer MLA model with joint
PCP2/DCP2 spanned NVIDIA and Ascend. Nine generations matched both
one-device references, including a 7,168-token input and two
concurrent requests.

\paragraph{Scale and cross-vendor comparison.}
Original-weight 32B, 72B, and 35B MoE models ran in 16-device
TP2$\times$PP8 layouts. A 32-device 32B TP2$\times$PP16 run completed
24 of 30 BurstGPT replay requests; none met the 4\,s TTFT,
100\,ms mean TPOT and 60\,s completion targets. These runs qualify
execution at those scales, not service-level performance. We have
not measured 64-device inference. Separately, in one two-device
32B PP2 pair across NVIDIA Blackwell and Huawei Ascend, \system{}
and FlagCX~\cite{flagcx} produced 23.21 and 20.72\,tokens/s, with
zero deadline hits in either arm and all 18 outputs matching.
The pair substitutes only the cross-host activation transport and
uses the same \system{} control plane. The FlagCX build adds an Ascend
PCI identifier fallback for initialization; its transport is unchanged.

Independent six-device PP3$\times$TP2 runs on original DeepSeek
V4.1 Flash (NVIDIA--PPU) and GLM-5.3 (NVIDIA--Ascend) each matched
all six fixed outputs against their NVIDIA references. At the same
open-loop arrivals as slice B, DeepSeek and GLM completed 18/28 and
14/28 and delivered 7.93 and 5.22 output tokens/s in the 60-second
window. The remaining requests timed out. Both runs yielded zero
qualified throughput even at 5\,s TTFT and 150\,ms TPOT. Fixed outputs
establish execution on these layouts, not sustainable service under load.
A separate DeepSeek start raised the sequence cap from two to four
at the same KV budget. It completed 23/28 requests and matched the
same six probes, with zero qualified throughput.

At the four-sequence cap we repeated the DeepSeek replay in four
independent starts, swapping only the PP activation transport. Plait
completed 23 and 24 of 28 requests versus 18 and 19 for Gloo, and
delivered 8.20--8.27 versus 7.55--7.85 output tokens/s. Neither path
qualified at 5\,s TTFT and 150\,ms TPOT. All six fixed probes matched
in every start. Among the 18 requests that completed on both paths
in each pair, only one and two full sequences matched. Independent
restarts also diverged within each path. This eager comparison does
not test tile bypass.
Serial probes already took 106--161\,ms per generated token on
average; under load the mean queue time of completed requests alone
was 65--77\,s.

With arrival intervals stretched by $8\times$, all eleven starts
completed 28/28 requests and matched all six fixed probes
(Table~\ref{tab:deepseek-ordered}). For the four Plait--Gloo starts,
mean engine queue time was 56--148\,ms. The two cross-path pairs
matched only five and three full open-loop sequences, respectively.

\begin{paperblock}{table}
\small
\begin{tabular}{@{}lrr@{}}
\toprule
PP path & Starts & Qualified tokens/device-s \\
\midrule
Original Plait & 2 & 0.552--0.609 \\
Gloo & 2 & 0.540 \\
64\,KiB split FIFO & 1 & 0.483 \\
Tiles for activations that fit the DMA window & 2 & 0.392--0.483 \\
Tiles for all activations & 4 & 0--0.103 \\
\bottomrule
\end{tabular}
\caption{Device-normalized DeepSeek goodput on six devices at the
lower arrival rate. The table uses 5\,s TTFT and 150\,ms TPOT; all
starts scored zero at 1\,s and 40\,ms. Ranges summarize starts.}
\label{tab:deepseek-ordered}
\end{paperblock}

Splitting FIFO at 64\,KiB outperformed tiling all activations at the
same granularity and staging cap. Batching tile calls, draining in
the background, and widening tiles at fixed pinned-memory budget
did not recover the original PP goodput. Routing larger activations
through the original path recovered part of the loss in both starts.
The worker executed batches in scheduler order in every arm. This
controls the payload path and does not test batch bypass.

\paragraph{Original-weight decode with ready rows.}
On the same DeepSeek PP3$\times$TP2 layout, we split a batch of two
independent decode requests into one-row forwards at the last stage.
Both arms use the same tile transport and 350\,ms device-stream hold
on one input lane of the PPU-to-PPU hop. Both arms use host-side TP
agreement on row readiness and differ only in dispatch order.
In two reverse-order pairs, both TP ranks completed the
unblocked row before release in 19/20 and 10/10 eligible ready batches,
versus 0/20 and 0/10 with FIFO dispatch. These completions preceded
release by 289--298\,ms when observed. All 16 concurrent outputs and
24 fixed probes matched their serial references. This first experiment
merges both rows before sampling. No controlled request met the strict
latency targets.

We then sampled each row when it finished and published its token
through vLLM before the batch reply. The whole FIFO, 16\,KiB split FIFO,
and ready tile paths used the same 350\,ms hold and 1\,MiB staging cap.
In two reverse-order blocks, the healthy row's token reached the client
333--360\,ms before its stalled sibling across 40 matched steps with
ready dispatch. It arrived 51--103\,ms later with whole FIFO and
51--62\,ms later with split FIFO, across 30 matched steps each.
All 36 fixed probes and 24 concurrent outputs matched the serial reference.
Across the 240\,s scoring windows, whole FIFO delivered 3.84--6.27,
split FIFO 4.11--4.70, and ready dispatch 4.15--5.63 output tokens/s.
The ranking of ready dispatch and whole FIFO reversed between blocks.
All six starts had zero goodput even at 5\,s TTFT and 150\,ms TPOT.
That prototype waits for the batch reply before executing the next PP step.

\paragraph{Successor execution and open-loop goodput.}
We reserved one worker slot and allowed an admitted successor to use
the same last-stage compute lane while the older row still lacked input.
Under the 350\,ms hold, both TP ranks completed all three admitted
successor forwards 158--181\,ms before release. The ordered worker RPC
reused each result. Six fixed and four concurrent outputs matched their
serial references; after a disconnect the engine suppressed a late token
and matched a subsequent probe. The successor's output token still
waits for its ordinary RPC.

To isolate early execution from prefetch, we kept the same admission,
double-buffered sends, feedback, and activation prefetch in all four
starts. Only the terminal forward moved ahead of its RPC. With the
350\,ms hold, both TP ranks finished before release in 20/20 eligible
early forwards and 0/20 ordered forwards. The two blocks match nine and
eight opportunities by repetition, request, and predecessor index.
The median paired advance in GPU completion was 281 and 286\,ms; the
client's gap between the predecessor and successor tokens shortened
by 50 and 52\,ms. All 24 fixed probes and 96 outputs from paired
requests matched their serial references.

Separately, we removed the hold and replayed the same 28 arrivals at
$8\times$ their original spacing. The original Plait transport, Gloo,
and the ready-row implementation ran in both orders on the same six
devices (Table~\ref{tab:deepseek-ready-goodput}). All runs completed all
requests and matched all 36 fixed probes. Only 6--8 of 28 full sequences
matched in each open-loop candidate--control pair. The candidate used
double-buffered sends and coalesced ready rows, but issued no successor
in either run. The goodput gain describes the combined implementation,
not the effect of running successors early.

\begin{paperblock}{table}
\small
\begin{tabular}{@{}lrrrr@{}}
\toprule
PP path & \multicolumn{2}{c}{Qualified tokens/device-s} & TTFT p95 & TPOT p95 \\
\cmidrule(lr){2-3}
 & Forward order & Reverse order & (s) & (ms) \\
\midrule
Original Plait & 0.518 & 0.651 & 4.25--4.85 & 294--360 \\
Gloo & 0.567 & 0.651 & 4.33--4.34 & 271--279 \\
Ready-row implementation & 0.967 & 1.037 & 3.84--4.06 & 217--231 \\
\bottomrule
\end{tabular}
\caption{DeepSeek V4.1 Flash on six devices with no injected hold and
a 480\,s scoring window. Goodput uses 5\,s TTFT and 150\,ms TPOT;
all three tighter targets yielded zero goodput. Tail ranges cover both
independent starts per path.}
\label{tab:deepseek-ready-goodput}
\end{paperblock}

\subsection{Placement search with late links}

In a deterministic fixture with 26 one-device hosts and a two-slot
layout, the earlier beam pruned the only prefix that led to a measured
route. Bounded exact search finds it. In a dense version of the same
fixture, the selected layout's modeled cost falls from 105.109 to
0.391\,ms per operation. On a larger fixture near the exact-search cap,
the median CPU search time rises from about 0.67 to 0.74\,ms. These
are placement decisions and planner timings, not serving results.

\subsection{Static prefill/decode comparison}

On original BF16 Qwen3-32B, the Plait and NIXL~\cite{nixl} handoffs
both match the cold reference on two fixed inputs, with 257 and 1,537
prompt tokens and 32 output tokens each. We verified external prefix
hits at decode and confirmed that both Blackwell devices became idle
after each arm. Under the 28-request BurstGPT slice, the original
8\,GiB Plait store completed 16 requests in each start versus 28
with NIXL. In a separate reverse-order comparison at the same
8\,GiB, releasing the KV pages on ticket completion raised the
completion count from 15/28 to 28/28 in both pairs. One legacy start
failed qualification and was rerun with the same devices and build.
The ticket arms still had a 16\,s TTFT p95 and zero goodput at
1\,s TTFT and 40\,ms TPOT. Reclaiming memory prevents handoff
rejection, but it does not make that replay satisfy the latency targets.

\subsection{Limits of independent progress}

GPU tiles change ordering, not model dependencies or link capacity.
The CUDA and Ascend adapters use host-polled events and pinned TCP
staging. A CUDA test replays a captured consumer after an upload
queued outside capture; the transfer itself is not captured. The
controlled 32B replay shows why transport bypass alone is insufficient:
coupling compute launch to transport admission lengthened token gaps.
Separating them within the same application window reduced both drain
time and tail gaps under injected skew; no request met both targets.
The Ampere--Ascend 35B comparison changes transport, not tile scheduling.
DeepSeek identifies a cost of tiling within an ordered worker: moving
a transfer out of the sender's critical path does not remove the
receiver's dependency on the entire batch. A ready-batch scheduler
must preserve the collective order of ranks sharing a TP group.
With two PPU input lanes and two NVIDIA TP ranks, both ranks complete
a later NCCL AllReduce before an older producer is released only when
the stage dispatches ready operations. The same tile transport with
FIFO execution cannot bypass it. This device test uses integer tensors.
DeepSeek's request-local publication brings early completion to the client
within the same decode step. With prefetch held fixed, the successor
forward finishes 281--286\,ms earlier under injected skew, but the
ordered RPC limits the reduction in the client's token gap to
50--52\,ms. The no-hold, low-rate comparison instead measures the
combined path: it improves goodput only at the loosest target and
neither run admits an early successor.

\paragraph{Where transport and scale remain limiting.}
Cross-host TCP still trails tuned NCCL at large messages, and staying
near native on one same-host path does not predict cross-vendor
throughput. The current results establish original-weight execution
at 16 devices and a partial 32-device replay, not 64-device serving.
Cross-host RDMA saturation and steady-state HIP VMM versus RCCL are
unmeasured.

\end{document}